\documentclass[11pt]{article}
\usepackage[letterpaper,top=1in,bottom=1in,left=1in,right=1in]{geometry}
\usepackage{graphicx} 
\usepackage{mycustom}
\usepackage{siunitx}
\usepackage{placeins}
\definecolor{darkred}{RGB}{180,0,0}
\title{
{\linespread{1.25}\selectfont
\textbf{Inference for the cluster jackknife instrumental variables estimator with many instruments}
\par}
}

\author{
Jingtong Wu$^a$, Hongwei Shi$^b$ and
Xu Guo$^{a}$\thanks{Corresponding author: Xu Guo.
Email: xustat12@bnu.edu.cn}\\[0.5em]
\parbox{0.9\textwidth}{
\centering\small\itshape
$^a$ School of Statistics, Beijing Normal University,
No.19 Xinjiekouwai Street, Haidian District,
Beijing 100875, China\\[0.3em]
$^b$ Department of Mathematical and Statistical Sciences,
University of Alberta,
University Commons 5-140,
Edmonton, Alberta T6G 2N8, Canada
}
}
    \date{}

\begin{document}

\maketitle
\newcommand{\mykeywords}[1]{\par\textbf{Keywords: }#1}

\begin{abstract}
In this paper, we derive the asymptotic normality of the recently proposed
cluster jackknife instrumental variables estimator (CJIVE) in clustered instrumental variable models with many instruments. We allow the dimension of the exogenous controls to diverge and establish a sufficient rate condition under which the bias induced by their inclusion is asymptotically negligible. We further construct a ratio-consistent estimator of the asymptotic variance, thereby enabling feasible inference for CJIVE. Numerical simulations and an empirical application illustrate the finite-sample performance and practical relevance of the proposed procedure.
\end{abstract}

\mykeywords{Asymptotic distribution, Clustered data, Jackknife, Many instruments.}


\section{Introduction}
Standard many-instrument asymptotic theory is often developed under independent sampling. However, clustered data are prevalent in empirical economics, medicine, and other social sciences, with their within-cluster correlation directly violating this critical premise. In the presence of many instruments, clustering can further reduce the effective sample size and increase the bias of conventional estimators such as two-stage least squares \citep{ligtenberg2025inference}. Moreover, ignoring within-cluster dependence can lead to underestimated standard errors and invalid statistical inference \citep{cameron2015practitioner}. Therefore, developing valid estimation and inference methods for clustered IV models with many instruments is of both theoretical and practical importance. In this article, we focus on the CJIVE proposed by \cite{frandsen2025cluster} and further study its theoretical properties, with particular attention to its asymptotic distribution and variance estimation.

For non-clustered IV models with many instruments, jackknife-based estimation and inference have been extensively studied; see, for example, \cite{angrist1999jackknife}, \cite{Hahn2004}, \cite{ackerberg2009improved}, \cite{chao2012}, and \cite{hansen2014instrumental}. However, these methods do not account for within-cluster dependence, and their direct application to clustered data may lead to additional bias and invalid inference. In recent years, several studies have considered jackknife estimation for clustered IV models. For instance, \cite{CHAO2023} developed jackknife IV estimators in the presence of cluster-specific effects and established their consistency and asymptotic normality.
In addition, \cite{frandsen2025cluster} proposed the CJIVE by replacing the conventional leave-one-observation-out construction with a leave-one-cluster-out scheme and established its consistency under many instruments and clustering. However, they did not derive its asymptotic distribution or provide a consistent variance estimator, leaving valid confidence interval construction unresolved.

We make two main contributions. First, we establish the asymptotic normality of CJIVE with many instruments while allowing the dimension of the exogenous controls to diverge. We derive a sufficient condition ensuring that the bias induced by the exogenous controls is asymptotically negligible in the limiting distribution. Second, we construct a ratio-consistent estimator of the asymptotic variance, thereby enabling valid feasible inference for CJIVE.

The remainder of the paper is organized as follows. Section \ref{section 2} reviews the CJIVE of \cite{frandsen2025cluster} and establishes its asymptotic normality together with a ratio-consistent variance estimator. Section \ref{section 4} presents the simulation results, and Section \ref{section 5} revisits the empirical application in \cite{frandsen2025cluster}. Section \ref{section 6} concludes. Proofs of the theoretical results are provided in the Supplementary Material.

\textbf{Notation.} For an $m\times n$ matrix $\bm{A}$, let $\|\bm{A}\|_2=\sqrt{\lambda_{\max}(\bm{A}^\top\bm{A})}$ denote its spectral norm. Let $[g]$ denote the set of indices corresponding to cluster $g$. Let $\bm{A}_{[g]}$ denote the $n_g\times n$ submatrix formed by the rows indexed by $[g]$. If $m=n$, let $\bm{A}_{[g,h]}$ denote the $n_g\times n_h$ submatrix obtained by further selecting the columns indexed by $[h]$. We use $\xrightarrow{d}$ and $\xrightarrow{p}$ to denote convergence in distribution and convergence in probability, respectively.

\section{Main results}\label{section 2}
We consider the following IV regression model: For $i=1,2,\cdots,n$, 
\begin{equation}\label{eq:1}
\begin{split}
y_i &= x_i\beta + \bm{W}_i^\top\bm{\gamma} + u_i, \\
x_i &= \bm{\Pi}^\top \bm{z}_i + \bm{W}_i^\top\bm{\delta}+ v_i,
\end{split}
\end{equation}
Here, $y_i\in \mathbb{R}$ is a scalar dependent variable. $x_i\in \mathbb{R}$ is an endogenous variable. $\bm{z}_i\in \mathbb{R}^k$ is a vector of IVs. $\bm{W}_i\in\mathbb{R}^w$ is a vector of covariates. $u_i\in\mathbb{R}$, $v_i\in\mathbb{R}$ are error terms. As in the many-instrument literature, $\bm{z}_i$ and $\bm{W}_i$ are treated as fixed. The observations are partitioned into $G$ known clusters of sizes $n_g$, $g=1,\ldots,G$, which may vary across clusters. Denote $\bm{y}=(y_1,\cdots,y_n)^\top,\bm{x}=(x_1,\cdots,x_n)^\top$, and define $\bm{Z}$, $\bm{W}$, $\bm{u}$, $\bm{v}$ analogously. We assume that $\{{\bm{u}}_{[g]},{\bm{v}}_{[g]}\}_{g=1}^G$ are mutually independent across clusters, with $\operatorname{E}({\bm{u}}_{[g]})=\operatorname{E}({\bm{v}}_{[g]})=\bm{0}$ and that $\bm{W}$ has full column rank. The CJIVE first partials the covariates out of the instruments by defining $\widetilde{\bm{Z}}=\bm{Q}_{w}\bm{Z}$, where $\bm{Q}_{w}=\bm{I}-\bm{W}(\bm{W}^\top\bm{W})^{-1}\bm{W}^\top$. Similarly, we denote the residualized variables by $\widetilde{\bm{y}}=\bm{Q}_{w}\bm{y}$, $\widetilde{\bm{x}}=\bm{Q}_{w}\bm{x}$, $\widetilde{\bm{u}}=\bm{Q}_{w}\bm{u}$ and
$\widetilde{\bm{v}}=\bm{Q}_{w}\bm{v}$. The CJIVE proposed by \cite{frandsen2025cluster} is then defined as 
$$\widehat{\beta}^{\mathrm{CJIVE}}=\frac{\widetilde{\bm{x}}^\top\{\bm{P}-\mathbb{D}(\bm{P})\}\bm{D}\widetilde{\bm{y}}}{\widetilde{\bm{x}}^\top\{\bm{P}-\mathbb{D}(\bm{P})\}\bm{D}\widetilde{\bm{x}}},$$
where $\bm{P}$ is the projection matrix $\widetilde{\bm{Z}}(\widetilde{\bm{Z}}^\top\widetilde{\bm{Z}})^{-1}\widetilde{\bm{Z}}^\top$, $\mathbb{D}(\bm{P})$ retains only the diagonal cluster blocks of $\bm{P}$, and $\bm{D}$ is block diagonal with $\bm{D}_{[g,g]}=(\bm{I}-\bm{P}_{[g,g]})^{-1}$. For brevity, define $\bm{C}=\bm{Q}_{w}\{\bm{P}-\mathbb{D}(\bm{P})\}\bm{D}\bm{Q}_{w}$. Then we have
\begin{equation*}
    \widehat{\beta}^{\mathrm{CJIVE}}=\beta+\frac{\widetilde{\bm{x}}^\top\{\bm{P}-\mathbb{D}(\bm{P})\}\bm{D}\widetilde{\bm{u}}}{\widetilde{\bm{x}}^\top\{\bm{P}-\mathbb{D}(\bm{P})\}\bm{D}\widetilde{\bm{x}}}=\beta+\frac{\bm{x}^\top\bm{C}\bm{u}}{\bm{x}^\top\bm{C}\bm{x}}.
\end{equation*}

We proceed to derive the asymptotic distribution of the CJIVE. We first state some assumptions.
\begin{Assumption}\label{Ass1}
Suppose that $\operatorname{rank}(\bm{P})=k$ and  $\|\bm{P}_{[g,g]}\|_2\leq c$ for some constant $c\in(0,1)$.
\end{Assumption}
\begin{Assumption}\label{Ass2}
Suppose that $k\to\infty$ as $G\to\infty$ and $n_{\max}^{6}/n\to 0$, where $n_{\max}=\max\{n_1,\cdots,n_G\}$.
\end{Assumption}
\begin{Assumption}\label{Ass3} 
Suppose that $\operatorname{E}(u_i^8)\leq C$, $\operatorname{E}(v_i^8)\leq C$ for some constant $C>0$. Moreover, denote $\bm{U}_g=\operatorname{E}(\bm{u}_{[g]}\bm{u}_{[g]}^\top)$, $\bm{V}_g=\operatorname{E}(\bm{v}_{[g]}\bm{v}_{[g]}^\top)$. Suppose that $0<1/C\leq \lambda_{\min}(\bm{U}_g)\leq\lambda_{\max}(\bm{U}_g)\leq n_gC$ and $0<1/C\leq \lambda_{\min}(\bm{V}_g)\leq\lambda_{\max}(\bm{V}_g)\leq n_gC$.
\end{Assumption}
\begin{Assumption}\label{Ass5}
Suppose that $0<1/C\leq \lambda_{\min}(\bm{M}_g)\leq\lambda_{\max}(\bm{M}_g)\leq n_g C$, where
$$\bm{M}_g=\operatorname{E}\!\left\{ \begin{pmatrix}
\bm{u}_{[g]}\bm{u}_{[g]}^\top & \bm{u}_{[g]}\bm{v}_{[g]}^\top\\
\bm{v}_{[g]}\bm{u}_{[g]}^\top & \bm{v}_{[g]}\bm{v}_{[g]}^\top
\end{pmatrix} \right\}.$$
\end{Assumption}
\begin{Assumption}\label{Ass4}
Suppose that $\|\widetilde{\bm{Z}}_{[g]}\bm{\Pi}\|_2^2\leq n_gC$, $\|\bm{Z}_{[g]}\bm{\Pi}\|_2^2\leq n_gC$ and $\|\bm{W}_{[g]}\bm{\delta}\|_2^2\leq n_gC$.
\end{Assumption}
\begin{Assumption}\label{Ass6}
Suppose that $\bm{\Pi}^\top\widetilde{\bm{Z}}^\top\widetilde{\bm{Z}}\bm{\Pi}/n\to\tau$ for some constant $\tau>0$.
\end{Assumption}
Assumptions~\ref{Ass1}--\ref{Ass4} largely follow those in \cite{ligtenberg2025inference}, with modifications to accommodate our setting. Assumption~\ref{Ass1} modifies the projection matrix in \cite{ligtenberg2025inference} by constructing it from the instruments after partialling out the exogenous controls. Assumption~\ref{Ass3} strengthens the moment condition from bounded fourth to bounded eighth moments, which still remains weaker than a sub-Gaussian condition. Assumption~\ref{Ass4} additionally imposes bounds on $\widetilde{\bm{Z}}_{[g]}\bm{\Pi}$ and $\bm{W}_{[g]}\bm{\delta}$. Similar conditions are considered in \cite{dou2025improved}. Assumption \ref{Ass6} is the relevance condition which is also considered in \cite{frandsen2025cluster}.

Let
$\Sigma_n=\operatorname{Var}(\bm{x}^\top\bm{C}\bm{u})$
and
$\Gamma_n=\bm{\Pi}^\top\widetilde{\bm{Z}}^\top
\widetilde{\bm{Z}}\bm{\Pi}$.
The asymptotic variance of CJIVE is then given by
$V_n=\Gamma_n^{-1}\Sigma_n\Gamma_n^{-1}$.
The following theorem establishes the asymptotic normality of CJIVE.

\begin{Theorem}\label{theo2}
    Under Assumptions \ref{Ass1} to \ref{Ass6}, if $k/n\to\kappa\in[0,1)$, $n_{\max}w=o(\sqrt{n})$, then as $G\to\infty$, 
    $$V_n^{-1/2}(\widehat{\beta}^{\mathrm{CJIVE}}-\beta)\xrightarrow{d}N(0,1).$$
\end{Theorem}

The condition $n_{\max}w=o(\sqrt{n})$ controls the additional bias induced by the exogenous controls. As documented in \cite{CHAO2023} and \cite{mikusheva2024weak}, in the presence of exogenous variables, the expectation term can be written as
$$\begin{aligned}
    \operatorname{E}\!\big[\widetilde{\bm{x}}^\top\{\bm{P}-\mathbb{D}(\bm{P})\}\bm{D}\widetilde{\bm{u}}\big]&=\operatorname{E}\!\big[\widetilde{\bm{v}}^\top\{\bm{P}-\mathbb{D}(\bm{P})\}\bm{D}\widetilde{\bm{u}}\big]=\operatorname{E}\!\big[\bm{v}^\top\bm{Q}_{w}\{\bm{P}-\mathbb{D}(\bm{P})\}\bm{D}\bm{Q}_{w}\bm{u}\big].
\end{aligned}$$
Notably, even if the diagonal cluster blocks of $\{\bm{P}-\mathbb{D}(\bm{P})\}\bm{D}$ are zero, the corresponding elements of $\bm{Q}_{w}\{\bm{P}-\mathbb{D}(\bm{P})\}\bm{D}\bm{Q}_{w}$ need not be zero. Consequently, $\operatorname{E}\!\big[\widetilde{\bm{x}}^\top\{\bm{P}-\mathbb{D}(\bm{P})\}\bm{D}\widetilde{\bm{u}}\big]$ need not vanish, thereby introducing an additional source of bias in CJIVE. The condition $n_{\max}w=o(\sqrt{n})$ ensures that this bias is negligible for asymptotic normality.

Finally, we construct a feasible estimator of the asymptotic variance of CJIVE. We estimate $\Gamma_n$ by $\widehat{\Gamma}=\bm{x}^\top\bm{C}\bm{x}$. Direct estimation of
$\Sigma_n$ is complicated by the diagonal cluster blocks of $\bm C$, which
induce a nonzero mean in $\bm{x}^\top\bm{C}\bm{u}$. Since $\operatorname{E}(\bm{x}^\top\bm{C}\bm{u})
=\operatorname{E}\{\bm{x}^\top\mathbb{D}(\bm{C})\bm{u}\}$, we consider the modified variance $\Sigma_n^\circ=\operatorname{Var}[\bm{x}^\top\{\bm{C}-\mathbb{D}(\bm{C})\}\bm{u}]$. Here $\mathbb{D}(\bm{C})$ retains only the diagonal cluster blocks of $\bm{C}$. Lemma~3 in the Supplementary Material shows that $\Sigma_n^\circ/\Sigma_n\to1$, so it suffices to consistently estimate $\Sigma_n^\circ$. Note that 
$$\begin{aligned}
    \Sigma_n^\circ&=\operatorname{E}\Big\{\Big(\sum_{g=1}^G\sum_{h\neq g}^G\bm{x}_{[g]}^\top\bm{C}_{[g,h]}\bm{u}_{[h]}\Big)^2\Big\}\\
    &=\operatorname{E}\Big\{\sum_{h=1}^G\Big(\sum_{g\neq h}^G\bm{x}_{[g]}^\top\bm{C}_{[g,h]}\bm{u}_{[h]}\Big)^2+\sum_{g=1}^G\sum_{h\neq g}^G\bm{x}_{[g]}^\top\bm{C}_{[g,h]}\bm{u}_{[h]}\bm{x}_{[h]}^\top\bm{C}_{[h,g]}\bm{u}_{[g]}\Big\}.
\end{aligned}$$
Removing the expectation and replacing $\bm{u}_{[g]}$ with $\widehat{\bm{u}}_{[g]}=\bm{y}_{[g]}-\bm{x}_{[g]}\widehat{\beta}^{\mathrm{CJIVE}}-\bm{W}_{[g]}\widehat{\bm{\gamma}}$, we have
$$\begin{aligned}
    \widehat{\Sigma}=\sum_{g=1}^G\Big(\sum_{h\neq g}^G\bm{x}_{[h]}^\top\bm{C}_{[h,g]}\widehat{\bm{u}}_{[g]}\Big)^2+\sum_{g=1}^G\sum_{h\neq g}^G\bm{x}_{[g]}^\top\bm{C}_{[g,h]}\widehat{\bm{u}}_{[h]}\bm{x}_{[h]}^\top\bm{C}_{[h,g]}\widehat{\bm{u}}_{[g]}.
\end{aligned}$$
Here $\widehat{\bm{\gamma}}=(\bm{W}^\top\bm{W})^{-1}\bm{W}^\top(\bm{y}-\bm{x}\widehat{\beta}^{\mathrm{CJIVE}})$. An estimator of \(V_n\) is therefore given by $\widehat{V}=\widehat{\Gamma}^{-1}\widehat{\Sigma}\widehat{\Gamma}^{-1}$. The following theorem establishes the ratio-consistency of $\widehat{V}$.
\begin{Theorem}\label{theo3}
    Under the conditions of Theorem~\ref{theo2}, if $n_{\max}^5w=o(n)$, then as $G\to\infty$, $\widehat{V}/V_n\xrightarrow{p}1.$
\end{Theorem}

Theorems~\ref{theo2} and~\ref{theo3} imply that replacing $V_n$ with $\widehat V$ yields asymptotically valid inference for $\beta$. In particular, an asymptotic \(100(1-\alpha)\%\) confidence interval for \(\beta\) is given by $$\left[\widehat{\beta}^{\mathrm{CJIVE}}-\widehat{V}^{1/2}z_{1-\alpha/2}~,~\widehat{\beta}^{\mathrm{CJIVE}}+\widehat{V}^{1/2}z_{1-\alpha/2}\right],$$ where $z_{1-\alpha/2}$ is the $1-\alpha/2$-quantile of the standard normal distribution.

\section{Numerical simulations}\label{section 4}
We conduct numerical simulations to evaluate the finite-sample performance of the proposed CJIVE inference procedure. Data are generated from model~\eqref{eq:1}. The sample is partitioned into $G$ clusters of equal size $\bar n$. The exogenous covariates are generated as
$\bm W_i=(W_{i1},\ldots,W_{iw})^\top$, with $W_{ij}\overset{\mathrm{i.i.d.}}{\sim}
\operatorname{Uniform}(-\sqrt{3},\sqrt{3})$. Following \cite{frandsen2025cluster}, clusters are randomly allocated across \(k\) judges as evenly as possible, ensuring that each judge receives at least one cluster, and $\bm z_i$ contains the corresponding judge indicators. We set $\bm\Pi=(1,2,\cdots,k)^\top/(k+1)$ and $\bm\gamma=\bm\delta=w^{-1/2}\bm 1_w$. The disturbances are generated as $\bm v_{[g]}=\bm v_{[g]}^{\mathrm{in}}+\bm v_{[g]}^{\mathrm{cl}}$,
where
$\bm v_{[g]}^{\mathrm{in}}\sim N(\bm 0,\sigma_{\mathrm{in}}^2\bm I_{n_g})$,
$\bm v_{[g]}^{\mathrm{cl}}=v_g\bm 1_{n_g}$,
$v_g\sim N(0,\sigma_{\mathrm{cl}}^2)$ and $\sigma_{\mathrm{in}}^2+\sigma_{\mathrm{cl}}^2=1$. We set $\bm u_{[g]}=\rho\bm v_{[g]}+\sqrt{1-\rho^2}\bm\varepsilon_{[g]}$ with $\bm\varepsilon_{[g]}\sim N(\bm 0,\bm I_{n_g})$. 
Thus, $\rho$ controls endogeneity and $\sigma_{\mathrm{cl}}^2$ controls within-cluster dependence. We set \(\beta=1\). 

We assess finite-sample performance along six dimensions: the number of clusters $G$, cluster size $\bar{n}$, the number of instruments $k$, the degree of endogeneity $\rho$, within-cluster dependence $\sigma_{\mathrm{cl}}^2$ and the number of covariates $w$. The baseline setting is $(G,\bar n,k,\rho,\sigma_{\mathrm{cl}}^2,w)=(450,10,150,0.6,0.6,1)$. Varying one parameter at a time, we consider $G\in\{300,450,600,750,900\}$, $\bar{n}\in\{5,10,15,20,25\}$, $k\in\{100,125,150,175,200\}$, $\rho\in\{0,0.2,0.4,0.6,0.8\}$, $\sigma_{\mathrm{cl}}^2\in\{0,0.2,0.4,0.6,0.8\}$ and $w\in\{1,10,20,30,40\}$. For comparison, we consider the cluster-robust confidence interval (CRCI) based on the variance estimator adopted by \cite{frandsen2025cluster} in their simulations. A detailed discussion of this variance estimator is provided in the Supplementary Material. Finite-sample performance is assessed by the empirical coverage probability of the nominal 95\% CI and its median length. Results are based on 500 replications.

Table~\ref{tab:simulation} reports the simulation results. The proposed CI
maintains coverage close to the nominal 95\% level across all designs,
whereas the CRCI generally exhibits undercoverage.
The undercoverage tends to become more pronounced as endogeneity and
within-cluster dependence increase.

\begin{table}[htbp]
\centering
\caption{Simulation results across alternative designs}
\label{tab:simulation}
\scriptsize
\setlength{\tabcolsep}{2.8pt}
\renewcommand{\arraystretch}{0.95}

\resizebox{\textwidth}{!}{
\begin{tabular}{
cc cc cc
@{\hspace{12pt}}
cc cc cc
}
\toprule
\noalign{\vskip -5pt}
\multicolumn{6}{c}{}
&
\multicolumn{6}{c}{} \\[-2.2ex]

\multirow{2}{*}{Factor}
& \multirow{2}{*}{Value}
& \multicolumn{2}{c}{Coverage Rate}
& \multicolumn{2}{c}{CI Length}
&
\multirow{2}{*}{Factor}
& \multirow{2}{*}{Value}
& \multicolumn{2}{c}{Coverage Rate}
& \multicolumn{2}{c}{CI Length} \\

\cmidrule(lr){3-6}
\cmidrule(lr){9-12}

&
& Proposed & CRCI
& Proposed & CRCI
&
&
& Proposed & CRCI
& Proposed & CRCI \\

\cmidrule(r){1-6}
\cmidrule(l){7-12}

\multirow{5}{*}{$G$}
& 300 & 0.948 & 0.920 & 0.450 & 0.365
&
\multirow{5}{*}{$\bar{n}$}
& 5  & 0.946 & 0.920 & 0.324 & 0.280 \\

& 450 & 0.948 & 0.920 & 0.282 & 0.240
&
& 10 & 0.948 & 0.920 & 0.282 & 0.240 \\

& 600 & 0.960 & 0.910 & 0.221 & 0.193
&
& 15 & 0.952 & 0.916 & 0.269 & 0.227 \\

& 750 & 0.944 & 0.914 & 0.185 & 0.165
&
& 20 & 0.942 & 0.900 & 0.270 & 0.226 \\

& 900 & 0.940 & 0.906 & 0.161 & 0.146
&
& 25 & 0.942 & 0.902 & 0.264 & 0.220 \\

\addlinespace[2pt]
\cmidrule(r){1-6}
\cmidrule(l){7-12}
\addlinespace[1pt]

\multirow{5}{*}{$k$}
& 100 & 0.962 & 0.932 & 0.243 & 0.216
&
\multirow{5}{*}{$\rho$}
& 0.0 & 0.944 & 0.942 & 0.141 & 0.141 \\

& 125 & 0.952 & 0.904 & 0.262 & 0.228
&
& 0.2 & 0.962 & 0.950 & 0.161 & 0.153 \\

& 150 & 0.948 & 0.920 & 0.282 & 0.240
&
& 0.4 & 0.950 & 0.918 & 0.212 & 0.189 \\

& 175 & 0.932 & 0.888 & 0.309 & 0.257
&
& 0.6 & 0.948 & 0.920 & 0.282 & 0.240 \\

& 200 & 0.942 & 0.900 & 0.331 & 0.272
&
& 0.8 & 0.934 & 0.892 & 0.362 & 0.300 \\

\addlinespace[2pt]
\cmidrule(r){1-6}
\cmidrule(l){7-12}
\addlinespace[1pt]

\multirow{5}{*}{$\sigma_{\mathrm{cl}}^2$}
& 0.0 & 0.940 & 0.938 & 0.111 & 0.108
&
\multirow{5}{*}{$w$}
& 1  & 0.948 & 0.920 & 0.282 & 0.240 \\

& 0.2 & 0.950 & 0.920 & 0.169 & 0.155
&
& 10 & 0.950 & 0.898 & 0.285 & 0.244 \\

& 0.4 & 0.940 & 0.898 & 0.223 & 0.197
&
& 20 & 0.948 & 0.898 & 0.278 & 0.239 \\

& 0.6 & 0.948 & 0.920 & 0.282 & 0.240
&
& 30 & 0.952 & 0.906 & 0.281 & 0.238 \\

& 0.8 & 0.950 & 0.890 & 0.346 & 0.287
&
& 40 & 0.940 & 0.884 & 0.283 & 0.241 \\

\bottomrule
\end{tabular}
}\\[6pt]
\begin{minipage}{0.98\textwidth}
\footnotesize
\textit{Notes:}
Proposed denotes the CI based on the proposed variance estimator, while
CRCI denotes the CI based on the cluster-robust standard error used by
\cite{frandsen2025cluster} in their simulations.
Coverage Rate denotes the empirical coverage probability of the nominal
95\% CI, and CI Length denotes the median interval length.
Results are based on 500 replications.
\end{minipage}
\end{table}

\section{Empirical application}\label{section 5}
We revisit the empirical application of
\cite{frandsen2025cluster} using court records from Miami-Dade County,
Florida, over the period 2006--2014, and complement their CJIVE point
estimate with confidence interval inference. We use the same sample construction and empirical specification, resulting in a sample of 91,421 defendants. We consider the linear IV model:
\[
y_i=x_i\beta+\bm{W}_i^\top\bm{\gamma}+u_i,
\]
where $y_i$ is an indicator for conviction, $x_i$ is an indicator for
pretrial release, and $\bm W_i$ contains the same controls as in
\cite{frandsen2025cluster}. Judge indicators are used as instruments for pretrial release and clusters are defined at the bail-hearing-shift level. Our implementation yields
$\widehat{\beta}^{\mathrm{CJIVE}}=-0.4203$. The estimate indicates that pretrial
release reduces the probability of conviction by approximately 42.03
percentage points. The proposed 95\% confidence interval is
$[-0.7890, -0.0516]$, while the CRCI benchmark yields the shorter interval $[-0.7804, -0.0603]$. 
The proposed interval excludes zero, providing evidence of a negative effect of pretrial release on the probability of conviction.

\section{Conclusions}\label{section 6}
This paper develops inference for CJIVE in clustered IV models with many instruments. We establish its asymptotic normality with diverging exogenous controls and derive a sufficient condition ensuring that the resulting bias is asymptotically negligible. We further construct a ratio-consistent estimator of the asymptotic variance, enabling feasible confidence interval inference. Simulation results show that the proposed CI attains near-nominal coverage, whereas the conventional cluster-robust CI tends to undercover. In the Miami-Dade application, we construct a 95\% CI for CJIVE, providing evidence of a negative effect of pretrial release on conviction.

\section*{Declaration of competing interests}
The authors report there are no competing interests to declare.

\section*{Funding sources}
This work is supported by the National Natural Science Foundation of China (Grant No.12322112) and the Fundamental Research Funds for the Central Universities.

\section*{Declaration of generative AI use}
During the preparation of this work, the authors used ChatGPT
(OpenAI, GPT-5.6) to assist with language editing and manuscript clarity and to check the presentation and internal consistency of the manuscript. After using this tool, the authors reviewed and edited the content as needed and take full responsibility for the content of the published article.

\section*{Data availability statement}
The data used in the empirical application are publicly available from the openICPSR replication archive of \cite{chyn2025data}. The individual-level data are not redistributed with this study. The replication code and output files for the simulations and empirical application are available from Mendeley Data at \url{https://doi.org/10.17632/k3z3kgdfrt.1}.
\printbibliography

\section*{Supplementary Material}
\setcounter{equation}{0}
\setcounter{section}{0}
\renewcommand{\thesection}{\Alph{section}}
\renewcommand{\thesubsection}{\Alph{section}.\arabic{subsection}}
\renewcommand{\theequation}{\Alph{section}.\arabic{equation}}
In the Supplementary Material, Section~\ref{0} provides a detailed discussion of the cluster-robust variance estimator used as a benchmark in the simulations. Sections~\ref{B}--\ref{C} contain the proofs of the Theorems~\ref{theo2}--\ref{theo3} presented in the main text, respectively, while Section~\ref{D} states the auxiliary lemmas used in these proofs and provides their corresponding proofs.

\textbf{Notations.} For an $m\times n$ matrix $\bm{A}$, let $\|\bm{A}\|_F=\sqrt{\operatorname{tr}(\bm{A}^\top\bm{A})}$ denote the Frobenius norm of $\bm{A}$. Let $\operatorname{vec}(\bm{A})$ represent the column vectorization of $\bm{A}$. Let $\otimes$ denote the Kronecker product. For random variable sequences $\{X_n\}_{n\geq 1}$ and positive sequences $\{a_n\}_{n\geq 1}$, we define $X_n=O_P(a_n)$ if $X_n/a_n$ is bounded in probability, and we define $X_n=o_P(a_n)$ if $X_n/a_n\xrightarrow{p}0$. For two positive sequences $\{b_n\}_{n\geq 1}$ and $\{d_n\}_{n\geq 1}$, we use $b_n\lesssim d_n$ to denote that there exists a positive constant $c$ satisfying $b_n\leq cd_n$. We use $b_n\gtrsim d_n$ to denote that there exists a positive constant $C$ satisfying $b_n\geq Cd_n$. Meanwhile we use $b_n\asymp d_n$ to denote that $b_n\lesssim d_n$ and $b_n\gtrsim d_n$. Furthermore, if $b_n\lesssim d_n$, we also write it as $b_n=O(d_n)$. In addition, for notational simplicity, throughout the subsequent proofs, we write
$\widetilde{n}$ in place of $n_{\max}$. We further define $\bm{\Omega}_g=\operatorname{E}(\bm{u}_{[g]}\bm{v}_{[g]}^\top)$, $\bm{U}=\operatorname{E}(\bm{u}\bm{u}^\top)$, $\bm{V}=\operatorname{E}(\bm{v}\bm{v}^\top)$ and $\bm{\Omega}=\operatorname{E}(\bm{u}\bm{v}^\top)$.

\section{The cluster-robust variance estimator in the simulations}\label{0}
In this section, we describe the cluster-robust variance estimator used as a
benchmark in the simulations and show through a counterexample that it is not,
in general, a consistent estimator of the asymptotic variance of CJIVE. Following \cite{frandsen2025cluster}, the cluster-robust IV variance formula is applied to CJIVE by treating the cluster-jackknife fitted
value as the instrument. Specifically, define
$\widehat{\bm p}=\bm D\{\bm P-\mathbb D(\bm P)\}\widetilde{\bm x}$ and let $\widehat{\bm e}
=\widetilde{\bm y}-\widetilde{\bm x}\widehat{\beta}^{\mathrm{CJIVE}}$ denote the corresponding residuals. Applying the conventional
cluster-robust IV variance formula with $\widehat{\bm p}$ as the instrument
gives
\begin{equation}\label{eq:cr_variance}
\widehat V_{\mathrm{CR}}
=
\frac{
\sum_{g=1}^{G}
(\widehat{\bm p}_{[g]}^\top
\widehat{\bm e}_{[g]})^2
}{
\left(
\widehat{\bm p}^{\top}\widetilde{\bm x}
\right)^2
}.
\end{equation}
Then the corresponding $100(1-\alpha)\%$  confidence interval is
\[
\left[
\widehat{\beta}^{\mathrm{CJIVE}}
-z_{1-\alpha/2}\widehat V_{\mathrm{CR}}^{1/2},
\;
\widehat{\beta}^{\mathrm{CJIVE}}
+z_{1-\alpha/2}\widehat V_{\mathrm{CR}}^{1/2}
\right].
\]

We next provide a counterexample showing that
$\widehat V_{\mathrm{CR}}$ is not, in general, ratio-consistent for the
asymptotic variance of CJIVE. The example contains no exogenous controls,
so the failure of the conventional variance estimator is unrelated to the
additional bias arising from partialling out $\bm W$.

Let $n=2m$ and let every observation constitute its own cluster, so that
$G=n$ and $n_{\max}=1$. Let the number of instruments be $k=m$ and
define $\bm z_{2r-1}=\bm z_{2r}=\bm e_r$ for $r=1,\ldots,m$,
where $\bm e_r$ denotes the $r$th canonical basis vector in
$\mathbb R^m$. Then we have $\bm Z^\top\bm Z=2\bm I_m$ and the projection matrix is 
\[
\bm P=\frac{1}{2}\operatorname{diag}
\left\{
\begin{pmatrix}1&1\\1&1\end{pmatrix},
\ldots,
\begin{pmatrix}1&1\\1&1\end{pmatrix}
\right\}.
\]
Hence $\mathbb D(\bm P)=\frac{1}{2}\bm I_n$, $\bm D=2\bm I_n$ and
\begin{equation}\label{eq:counter_C}
\{\bm P-\mathbb D(\bm P)\}\bm D
=
\operatorname{diag}
\left\{
\begin{pmatrix}0&1\\1&0\end{pmatrix},
\ldots,
\begin{pmatrix}0&1\\1&0\end{pmatrix}
\right\}.
\end{equation}
We set $\bm\Pi=\mu\bm 1_m$ for some constant $\mu\neq0$. The first-stage
equation is then $x_i=\mu+v_i$.
Suppose that $\{(u_i,v_i)\}_{i=1}^{n}$ are independently and identically
distributed with finite eighth moments and
\[
\operatorname{E}(u_i)=\operatorname{E}(v_i)=0,
\quad
\operatorname{Var}(u_i)=\sigma_u^2>0,
\quad
\operatorname{Var}(v_i)=\sigma_v^2>0,
\quad
\operatorname{E}(u_iv_i)=\omega,
\quad
0<|\omega|<\sigma_u\sigma_v.
\]
Note that
\[
\frac{k}{n}=\frac12,
\qquad
\max_i P_{ii}=\frac12<1,
\qquad
\Gamma_n
=
\bm\Pi^\top\bm Z^\top\bm Z\bm\Pi
=
n\mu^2,
\]
so this construction satisfies the framework considered in the main text.

By Equation \eqref{eq:counter_C}, we have
$$\begin{aligned}
    \Sigma_n&=\operatorname{Var}\!\big[\bm x^\top\{\bm P-\mathbb D(\bm P)\}\bm D\bm u\big]\\
    &=\sum_{r=1}^m\operatorname{Var}(x_{2r-1}u_{2r}+x_{2r}u_{2r-1})\\
    &=\sum_{r=1}^m\big\{\!\operatorname{E}(x_{2r-1}^2)\sigma_u^2+\operatorname{E}(x_{2r}^2)\sigma_u^2+2\operatorname{E}(x_{2r-1}u_{2r-1})\operatorname{E}(x_{2r}u_{2r})\big\}\\
    &=2m\left\{(\mu^2+\sigma_v^2)\sigma_u^2+\omega^2\right\}.
\end{aligned}$$
Therefore, we can conclude that
\begin{equation}\label{eq:counter_true}
V_n=\frac{\Sigma_n}{\Gamma_n^2}=\frac{(\mu^2+\sigma_v^2)\sigma_u^2+\omega^2}{n\mu^4}.
\end{equation}

On the other hand, combined with Equation \eqref{eq:counter_C}, we have $\widehat{p}_{2r-1}=x_{2r}$, $\widehat{p}_{2r}=x_{2r-1}$. Then
$$\begin{aligned}
    \widehat{V}_{\mathrm{CR}}=\frac{\sum_{r=1}^m\{(x_{2r}\widehat{e}_{2r-1})^2+(x_{2r-1}\widehat{e}_{2r})^2\}}{4(\sum_{r=1}^mx_{2r-1}x_{2r})^2}
\end{aligned}$$
We first establish the probability limit of the denominator. By the law of large numbers, we have
\[
\frac{1}{m}
\sum_{r=1}^m
x_{2r-1}x_{2r}
\xrightarrow{p}
\operatorname{E}(x_{2r-1}x_{2r})
=
\mu^2.
\]
Since $n=2m$, it follows that
\begin{equation}\label{eq:counter_denominator}
\frac{
4(\sum_{r=1}^m x_{2r-1}x_{2r})^2
}{n^2\mu^4}
\xrightarrow{p} 1.
\end{equation}
We next consider the numerator of $\widehat{V}_{\mathrm{CR}}$. Let $\delta_n=
\widehat\beta^{\mathrm{CJIVE}}-\beta$.
By Theorem~\ref{theo2}, we have $$\delta_n=O_p(V_n^{1/2})=O_p(n^{-1/2}),$$
where the last equality follows from Equation~\eqref{eq:counter_true}. Note that $\widehat e_i=u_i-x_i\delta_n$, then we have
$$\begin{aligned}
    &\frac{1}{n}\sum_{r=1}^m\left\{(x_{2r}\widehat e_{2r-1})^2+(x_{2r-1}\widehat e_{2r})^2\right\}\\
    =&\underbrace{\frac{1}{n}\sum_{r=1}^m\left\{x_{2r}^2u_{2r-1}^2+x_{2r-1}^2u_{2r}^2\right\}}_{J_1}-\underbrace{\frac{2\delta_n}{n}\sum_{r=1}^m\left\{x_{2r}^2x_{2r-1}u_{2r-1}+x_{2r-1}^2x_{2r}u_{2r}\right\}}_{J_2}+\underbrace{\frac{2\delta_n^2}{n}\sum_{r=1}^mx_{2r-1}^2x_{2r}^2}_{J_3}.
\end{aligned}$$
For the first term $J_1$, By the law of large numbers, we have
$$\begin{aligned}
    \frac{1}{m}\sum_{r=1}^m\left\{x_{2r}^2u_{2r-1}^2+x_{2r-1}^2u_{2r}^2\right\}\xrightarrow{p}\operatorname{E}\!\left\{x_{2r}^2u_{2r-1}^2+x_{2r-1}^2u_{2r}^2\right\}=2(\mu^2+\sigma_v^2)\sigma_u^2.
\end{aligned}$$
Therefore, we can obtain that
\begin{equation}\label{eq:J1}
    J_1\xrightarrow{p}(\mu^2+\sigma_v^2)\sigma_u^2.
\end{equation}
For the second term $J_2$, note that
$$\begin{aligned}
    &\operatorname{E}\Big|\sum_{r=1}^m\!\left(x_{2r}^2x_{2r-1}u_{2r-1}+x_{2r-1}^2x_{2r}u_{2r}\right)\Big|\\
    \leq&\sum_{r=1}^m\operatorname{E}\Big\{|x_{2r}^2x_{2r-1}u_{2r-1}|+|x_{2r-1}^2x_{2r}u_{2r}|\Big\}\\
    \lesssim&\sum_{r=1}^m\Big\{\!\operatorname{E}(x_{2r}^2)\operatorname{E}(|x_{2r-1}u_{2r-1}|)+\operatorname{E}(x_{2r-1}^2)\operatorname{E}(|x_{2r}u_{2r}|)\Big\}=O(n).
\end{aligned}$$
Therefore, by Markov's inequality, we have
$$\sum_{r=1}^m\!\left(x_{2r}^2x_{2r-1}u_{2r-1}+x_{2r-1}^2x_{2r}u_{2r}\right)=O_p(n).$$
Furthermore, we have
\begin{equation}\label{eq:J2}
    J_2=O_p(1)\cdot O_p(n^{-1/2})=o_p(1).
\end{equation}
For the third term $J_3$, note that
$$\begin{aligned}
    &\operatorname{E}\Big(\sum_{r=1}^mx_{2r-1}^2x_{2r}^2\Big)=\sum_{r=1}^m\operatorname{E}(x_{2r-1}^2)\operatorname{E}(x_{2r}^2)=O(n).
\end{aligned}$$
Therefore, by Markov's inequality, we have
$$\sum_{r=1}^mx_{2r-1}^2x_{2r}^2=O_p(n).$$
Furthermore, we have
\begin{equation}\label{eq:J3}
    J_3=O_p(1)\cdot O_p(n^{-1})=o_p(1).
\end{equation}
Combined with Equations~\eqref{eq:J1}, \eqref{eq:J2}, \eqref{eq:J3}, we have
$$\frac{1}{n}\sum_{r=1}^m\left\{(x_{2r}\widehat e_{2r-1})^2+(x_{2r-1}\widehat e_{2r})^2\right\}=(\mu^2+\sigma_v^2)\sigma_u^2+o_p(1).$$
Then combined with Equation~\eqref{eq:counter_denominator}, we have
$$\begin{aligned}
    \frac{\widehat{V}_{\mathrm{CR}}}{V_n}\xrightarrow{p}\frac{(\mu^2+\sigma_v^2)\sigma_u^2}{(\mu^2+\sigma_v^2)\sigma_u^2+\omega^2}<1,
\end{aligned}$$
where the strict inequality follows from $\omega\neq0$. Therefore,
the conventional cluster-robust variance estimator is not
ratio-consistent for the asymptotic variance of CJIVE.

The source of the inconsistency is the nonzero covariance between the two CJIVE score components within each pair $\operatorname{Cov}(
x_{2r}u_{2r-1},x_{2r-1}u_{2r})=\omega^2.$
This covariance is omitted by the above cluster-robust variance estimator, leading to undercoverage when $|\omega|$ is large.

\setcounter{equation}{0}
\section{Proof of Theorem \ref{theo2}}\label{B}
\begin{proof}
Note that
$$\begin{aligned}
    V_n^{-1/2}(\widehat{\beta}^{\mathrm{CJIVE}}-\beta)=\Sigma_n^{-1/2}\Gamma_n\cdot\frac{\bm{x}^\top\bm{C}\bm{u}}{\bm{x}^\top\bm{C}\bm{x}}=\frac{\Gamma_n}{\bm{x}^\top\bm{C}\bm{x}}\cdot\Sigma_n^{-1/2}\bm{x}^\top\bm{C}\bm{u}.
\end{aligned}$$
By Lemma~\ref{lemma0}, we can obtain that
\begin{equation}\label{eq:A.2}
    \bm{x}^\top\bm{C}\bm{x}=\Gamma_n\{1+o_p(1)\}\Rightarrow \frac{\Gamma_n}{\bm{x}^\top\bm{C}\bm{x}}=1+o_p(1).
\end{equation}
Then it suffices to prove that $\Sigma_n^{-1/2}\bm{x}^\top\bm{C}\bm{u}\xrightarrow{d}N(0,1)$. Note that
$$\begin{aligned}
    \bm{x}^\top\bm{C}\bm{u}&=\bm{\Pi}^\top\bm{Z}^\top\bm{Q}_w\{\bm{P}-\mathbb{D}(\bm{P})\}\bm{D}\bm{Q}_w\bm{u}+\bm{v}^\top\bm{C}\bm{u}\\
    &=\bm{\Pi}^\top\widetilde{\bm{Z}}^\top\{\bm{P}-\mathbb{D}(\bm{P})\}\bm{D}\bm{Q}_w\bm{u}+\bm{v}^\top\bm{C}\bm{u}\\
    &=\bm{\Pi}^\top\widetilde{\bm{Z}}^\top\{\bm{I}-\mathbb{D}(\bm{P})\}\bm{D}\bm{Q}_w\bm{u}+\bm{v}^\top\bm{C}\bm{u}\\
    &=\bm{\Pi}^\top\widetilde{\bm{Z}}^\top\bm{u}+\bm{v}^\top\bm{C}\bm{u}.
\end{aligned}$$
Note that $\operatorname{E}(\bm{x}^\top\bm{C}\bm{u})\neq 0$. Therefore, we consider to prove the following Equations \eqref{eq:A.3} and \eqref{eq:A.4}. 
\begin{equation}\label{eq:A.3}
    \Sigma_n^{-1/2}\!\big\{\bm{x}^\top\bm{C}\bm{u}-\operatorname{E}(\bm{x}^\top\bm{C}\bm{u})\big\}\xrightarrow{d}N(0,1).
\end{equation}
\begin{equation}\label{eq:A.4}
    \Sigma_n^{-1/2}\operatorname{E}(\bm{x}^\top\bm{C}\bm{u})=o_p(1).
\end{equation}

\textbf{We first consider to prove Equation \eqref{eq:A.3}.} Note that $\operatorname{E}(\bm{x}^\top\bm{C}\bm{u})=\sum_{g=1}^G\operatorname{E}(\bm{v}_{[g]}^\top\bm{C}_{[g,g]}\bm{u}_{[g]}).$
We further define $m_g=\bm{v}_{[g]}^\top\bm{C}_{[g,g]}\bm{u}_{[g]}-\operatorname{E}(\bm{v}_{[g]}^\top\bm{C}_{[g,g]}\bm{u}_{[g]})$. Then we have
$$\begin{aligned}
    \bm{x}^\top\bm{C}\bm{u}-\operatorname{E}(\bm{x}^\top\bm{C}\bm{u})=&\sum_{g=1}^G\bm{\Pi}^\top\widetilde{\bm{Z}}_{[g]}^\top\bm{u}_{[g]}+\sum_{g=1}^G\sum_{h\neq g}^G\bm{v}_{[g]}^\top\bm{C}_{[g,h]}\bm{u}_{[h]}+\sum_{g=1}^Gm_g\\
    =&\sum_{g=1}^G\bm{\Pi}^\top\widetilde{\bm{Z}}_{[g]}^\top\bm{u}_{[g]}+\sum_{g=2}^G\sum_{h=1}^{g-1}\left(\bm{v}_{[g]}^\top\bm{C}_{[g,h]}\bm{u}_{[h]}+\bm{v}_{[h]}^\top\bm{C}_{[h,g]}\bm{u}_{[g]}\right)+\sum_{g=1}^Gm_g.
\end{aligned}$$
For simplicity of notation, define $A_{gG}=\Sigma_n^{-1/2}\bm{\Pi}^\top\widetilde{\bm{Z}}_{[g]}^\top\bm{u}_{[g]}$, $B_{gG}=\Sigma_n^{-1/2}\sum_{h=1}^{g-1}(\bm{v}_{[g]}^\top\bm{C}_{[g,h]}\bm{u}_{[h]}+\bm{v}_{[h]}^\top\bm{C}_{[h,g]}\bm{u}_{[g]})$ and $C_{gG}=\Sigma_n^{-1/2}m_g$.
Furthermore, we define $y_{gG}=A_{gG}+B_{gG}+C_{gG}$. Then we have
$$\begin{aligned}
    \Sigma_n^{-1/2}\!\big\{\bm{x}^\top\bm{C}\bm{u}-\operatorname{E}(\bm{x}^\top\bm{C}\bm{u})\big\}=A_{1G}+C_{1G}+\sum_{g=2}^Gy_{gG}.
\end{aligned}$$

We want to prove that $A_{1G}=o_p(1)$ and $C_{1G}=o_p(1)$. 

First, we establish the lower bound of $\Sigma_n$. Note that
$$\begin{aligned}
    \Sigma_n&=\operatorname{E}\Big\{\Big(\sum_{g=1}^G\bm{\Pi}^\top\widetilde{\bm{Z}}_{[g]}^\top\bm{u}_{[g]}+\sum_{g=1}^G m_g\Big)^2\Big\}+\operatorname{E}\Big\{\Big(\sum_{g=1}^G\sum_{h\neq g}^G\bm{v}_{[g]}^\top\bm{C}_{[g,h]}\bm{u}_{[h]}\Big)^2\Big\}\\
    &\geq \sum_{g=1}^G\operatorname{E}\{(\bm{\Pi}^\top\widetilde{\bm{Z}}_{[g]}^\top\bm{u}_{[g]})^2\}+\sum_{g=1}^G\operatorname{E}(m_g^2)+2\sum_{g=1}^G\operatorname{E}(\bm{\Pi}^\top\widetilde{\bm{Z}}_{[g]}^\top\bm{u}_{[g]}m_g)\\
    &\geq \sum_{g=1}^G\operatorname{E}\{(\bm{\Pi}^\top\widetilde{\bm{Z}}_{[g]}^\top\bm{u}_{[g]})^2\}+\sum_{g=1}^G\operatorname{E}(m_g^2)-2\sqrt{\sum_{g=1}^G\operatorname{E}\{(\bm{\Pi}^\top\widetilde{\bm{Z}}_{[g]}^\top\bm{u}_{[g]})^2\}}\cdot\sqrt{\sum_{g=1}^G\operatorname{E}(m_g^2)}.
\end{aligned}$$
By Assumptions \ref{Ass3} and \ref{Ass6}, we have
$$\begin{aligned}
    \sum_{g=1}^G\operatorname{E}\{(\bm{\Pi}^\top\widetilde{\bm{Z}}_{[g]}^\top\bm{u}_{[g]})^2\}=\sum_{g=1}^G\bm{\Pi}^\top\widetilde{\bm{Z}}_{[g]}^\top\bm{U}_g\widetilde{\bm{Z}}_{[g]}\bm{\Pi}\gtrsim\sum_{g=1}^G\bm{\Pi}^\top\widetilde{\bm{Z}}_{[g]}^\top\widetilde{\bm{Z}}_{[g]}\bm{\Pi}=\bm{\Pi}^\top\widetilde{\bm{Z}}^\top\widetilde{\bm{Z}}\bm{\Pi}\gtrsim n.
\end{aligned}$$
In addition, by Assumption \ref{Ass3}, we have
$$\begin{aligned}
    \sum_{g=1}^G \operatorname{E}(m_g^2)\lesssim\sum_{g=1}^G\operatorname{E}\{(\bm{v}_{[g]}^\top\bm{C}_{[g,g]}\bm{u}_{[g]})^2\}\leq\sum_{g=1}^G\|\bm{C}_{[g,g]}\|_F^2\operatorname{E}\!\big\{\|\bm{v}_{[g]}\|_2^2\|\bm{u}_{[g]}\|_2^2\big\}\lesssim\widetilde{n}^2\sum_{g=1}^G\|\bm{C}_{[g,g]}\|_F^2=\widetilde{n}^2\|\mathbb{D}(\bm{C})\|_F^2,
\end{aligned}$$
where the last inequality follows from
$$\begin{aligned}
    \operatorname{E}\!\big\{\|\bm{v}_{[g]}\|_2^2\|\bm{u}_{[g]}\|_2^2\big\}=\sum_{i\in[g]}\sum_{j\in[g]}\operatorname{E}(v_i^2u_j^2)=O(n_g^2).
\end{aligned}$$
Note that by Assumption \ref{Ass1},
\begin{equation}\label{eq:A.5}
    \begin{aligned}
        \|\mathbb{D}(\bm{C})\|_F^2&\leq\|\bm{C}-\{\bm{P}-\mathbb{D}(\bm{P})\}\bm{D}\|_F^2\\
        &\lesssim\|\bm{P}_w\{\bm{P}-\mathbb{D}(\bm{P})\}\bm{D}\|_F^2+\|\{\bm{P}-\mathbb{D}(\bm{P})\}\bm{D}\bm{P}_w\|_F^2+\|\bm{P}_w\{\bm{P}-\mathbb{D}(\bm{P})\}\bm{D}\bm{P}_w\|_F^2\\
        &\lesssim\operatorname{tr}(\bm{P}_w)\|\{\bm{P}-\mathbb{D}(\bm{P})\}\|_2^2\|\bm{D}\|_2^2=O(w).
    \end{aligned}
\end{equation}
Then we have $\sum_{g=1}^G\operatorname{E}(m_g^2)=O(\widetilde{n}^2w)=o(n)$. 
Then we can conclude that
\begin{equation}\label{eq:A.6}
 \Sigma_n\gtrsim\sum_{g=1}^G\operatorname{E}\{(\bm{\Pi}^\top\widetilde{\bm{Z}}_{[g]}^\top\bm{u}_{[g]})^2\}\gtrsim n.
\end{equation}
Then combined with Equation \eqref{eq:A.6}, Assumptions \ref{Ass2}, \ref{Ass3} and \ref{Ass4}, we have
$$\begin{aligned}
    \operatorname{E}(A_{1G}^2)\lesssim\frac{1}{n}\bm{\Pi}^\top\widetilde{\bm{Z}}_{[1]}^\top\bm{U}_1\widetilde{\bm{Z}}_{[1]}\bm{\Pi}\lesssim\frac{\widetilde{n}}{n}\bm{\Pi}^\top\widetilde{\bm{Z}}_{[1]}^\top\widetilde{\bm{Z}}_{[1]}\bm{\Pi}\lesssim\frac{\widetilde{n}^2}{n}\to 0.
\end{aligned}$$
By Markov's inequality, we have $A_{1G}=o_p(1)$. Meanwhile, by Equation \eqref{eq:A.6}, we have
$$\begin{aligned}
    \operatorname{E}(C_{1G}^2)&\lesssim\frac{1}{n}\operatorname{E}(\bm{v}_{[1]}^\top\bm{C}_{[1,1]}\bm{u}_{[1]}\bm{u}_{[1]}^\top\bm{C}_{[1,1]}^\top\bm{v}_{[1]})\\
    &=\frac{1}{n}\operatorname{tr}\left\{(\bm{C}_{[1,1]}\otimes\bm{C}_{[1,1]})\operatorname{E}[\operatorname{vec}(\bm{u}_{[1]}\bm{u}_{[1]}^\top)\operatorname{vec}(\bm{v}_{[1]}\bm{v}_{[1]}^\top)^\top]\right\}\\
    &\leq\frac{1}{n}\big\|\bm{C}_{[1,1]}\otimes\bm{C}_{[1,1]}\big\|_F \big\|\operatorname{E}\{\operatorname{vec}(\bm{u}_{[1]}\bm{u}_{[1]}^\top)\operatorname{vec}(\bm{v}_{[1]}\bm{v}_{[1]}^\top)^\top\}\big\|_F\\
    &\leq\frac{1}{n}\|\bm{C}_{[1,1]}\|_F^2\operatorname{E}\big\{\|\bm{u}_{[g]}\|_F^2\|\bm{v}_{[g]}\|_F^2\big\}
\end{aligned}$$
By Assumption \ref{Ass3}, we have
$$\begin{aligned}
    \operatorname{E}\big\{\|\bm{u}_{[g]}\|_F^2\|\bm{v}_{[g]}\|_F^2\big\}=\operatorname{E}\Big\{\big(\sum_{i\in[g]}u_i^2\big)\big(\sum_{i\in[g]}v_i^2\big)\Big\}=\operatorname{E}\Big\{\sum_{i,j\in[g]}u_i^2v_j^2\Big\}\lesssim n_g^2.
\end{aligned}$$
In addition, for the matrix $\bm{C}$, from Assumption \ref{Ass1}, we have
\begin{equation}\label{eq:A.7}
    \begin{split}
        \lambda_{\max}(\bm{C}^\top\bm{C})&=\lambda_{\max}\big(\bm{Q}_W\bm{D}\{\bm{P}-\mathbb{D}(\bm{P})\}\bm{Q}_W\{\bm{P}-\mathbb{D}(\bm{P})\}\bm{D}\bm{Q}_W\big)\\
    &\lesssim\lambda_{\max}\big(\{\bm{P}-\mathbb{D}(\bm{P})\}\{\bm{P}-\mathbb{D}(\bm{P})\}\big)=O(1).
    \end{split}
\end{equation}
Then we have
\begin{equation}\label{eq:A.8}
    \|\bm{C}_{[g,g]}\|_F^2\leq\operatorname{tr}\big\{(\bm{C}^\top\bm{C})_{[g,g]}\big\}=n_g\lambda_{\max}(\bm{C}^\top\bm{C})=O(n_g).
\end{equation}
Then by Assumption \ref{Ass2}, we have $\operatorname{E}(C_{1G}^2)\lesssim n_1^3/n\to 0$. By Markov's inequality, we have $C_{1G}=o_p(1)$.

Because $A_{1G}=o_p(1)$ and $C_{1G}=o_p(1)$, we have
$$\begin{aligned}
    \Sigma_n^{-1/2}\!\big\{\bm{x}^\top\bm{C}\bm{u}-\operatorname{E}(\bm{x}^\top\bm{C}\bm{u})\big\}=\sum_{g=2}^Gy_{gG}+o_p(1).
\end{aligned}$$
Then it suffices to prove that $\sum_{g=2}^G y_{gG}\xrightarrow{d} N(0,1)$. Define $\bm{\mathcal{F}}_{g}=\sigma\{\bm{u}_{[1]},\cdots,\bm{u}_{[g]};\bm{v}_{[1]},\cdots,\bm{v}_{[g]}\}$. Then we can obtain that $\bm{\mathcal{F}}_{g-1}\subset\bm{\mathcal{F}}_{g}$ and $\mathbb{\operatorname{E}}(y_{gG}|\bm{\mathcal{F}}_{g-1})=0$. As a result, $\{y_{gG},\bm{\mathcal{F}}_g;1\leq g\leq G, G\geq2\}$ is a martingale difference array. Furthermore, we aim to prove $\sum_{g=2}^G y_{gG}\xrightarrow{d} N(0,1)$ via the martingale central limit theorem. Define $s_G^2=\mathbb{\operatorname{E}}\{(\sum_{g=2}^Gy_{gG})^2\}=\sum_{g=2}^G\mathbb{\operatorname{E}}(y_{gG}^2)$ and $S_G^2=\sum_{g=2}^G\mathbb{\operatorname{E}}(y_{gG}^2|\bm{\mathcal{F}}_{g-1})$. Note that
$$\begin{aligned}
    s_G^2=\mathbb{\operatorname{E}}\Big\{(\sum_{g=2}^Gy_{gG})^2\Big\}&=\operatorname{E}\Big[\big\{\Sigma_n^{-1/2}\widetilde{\bm{x}}^\top\bm{C}\widetilde{\bm{u}}-\Sigma_n^{-1/2}\operatorname{E}(\widetilde{\bm{x}}^\top\bm{C}\widetilde{\bm{u}})-A_{1G}-C_{1G}\big\}^2\Big]\\
    &=\Sigma_n^{-1}\operatorname{E}\Big[\{\widetilde{\bm{x}}^\top\bm{C}\widetilde{\bm{u}}-\operatorname{E}(\widetilde{\bm{x}}^\top\bm{C}\widetilde{\bm{u}})\}^2\Big]-\operatorname{E}\Big\{(A_{1G}+C_{1G})^2\Big\}\to 1,
\end{aligned}$$
where the last equality follows from $\operatorname{E}(A_{1G}^2)\to 0$ and $\operatorname{E}(C_{1G}^2)\to 0$.
Then it suffices to prove the following two conditions \eqref{eq:A.9} and \eqref{eq:A.10}. For any $\epsilon>0$, 
\begin{equation}\label{eq:A.9}
    \operatorname{P}\Big(|S_G^2-s_G^2|>\epsilon\Big)\to0.
\end{equation}
\begin{equation}\label{eq:A.10}
    \sum_{g=2}^G\mathbb{\operatorname{E}}(y_{gG}^4)\to0.
\end{equation}

\textbf{Proof of the converging conditional variance condition \eqref{eq:A.9}}. Note that
$$\begin{aligned}
    S_G^2-s_G^2&=\sum_{g=2}^G\operatorname{E}\Big\{(A_{gG}+B_{gG}+C_{gG})^2\big|\bm{\mathcal{F}}_{g-1}\Big\}-\sum_{g=2}^G\operatorname{E}\Big\{(A_{gG}+B_{gG}+C_{gG})^2\Big\}\\
    &=\underbrace{\sum_{g=2}^G\Big\{\operatorname{E}(A_{gG}^2|\bm{\mathcal{F}}_{g-1})-\operatorname{E}(A_{gG}^2)\Big\}}_{S_1}+\underbrace{\sum_{g=2}^G\Big\{\operatorname{E}(B_{gG}^2|\bm{\mathcal{F}}_{g-1})-\operatorname{E}(B_{gG}^2)\Big\}}_{S_2}\\
    &+\underbrace{\sum_{g=2}^G\Big\{\operatorname{E}(C_{gG}^2|\bm{\mathcal{F}}_{g-1})-\operatorname{E}(C_{gG}^2)\Big\}}_{S_3}+\underbrace{2\sum_{g=2}^G\Big\{\operatorname{E}(A_{gG}B_{gG}|\bm{\mathcal{F}}_{g-1})-\operatorname{E}(A_{gG}B_{gG})\Big\}}_{S_4}\\
    &+\underbrace{2\sum_{g=2}^G\Big\{\operatorname{E}(A_{gG}C_{gG}|\bm{\mathcal{F}}_{g-1})-\operatorname{E}(A_{gG}C_{gG})\Big\}}_{S_5}+\underbrace{2\sum_{g=2}^G\Big\{\operatorname{E}(B_{gG}C_{gG}|\bm{\mathcal{F}}_{g-1})-\operatorname{E}(B_{gG}C_{gG})\Big\}}_{S_6}.
\end{aligned}$$
Then by the absolute value triangle inequality and the subadditivity of probability, we have
\begin{equation}\label{eq:A.11}
    \operatorname{P}\Big(|S_G^2-s_G^2|>\epsilon\Big)\leq \sum_{i=1}^6\operatorname{P}\Big(|S_i|>\epsilon/6\Big).
\end{equation}

First, we consider the term $S_1$, $S_3$ and $S_5$. Note that 
$$\operatorname{E}(A_{gG}^2|\bm{\mathcal{F}}_{g-1})=\operatorname{E}(A_{gG}^2),~~\operatorname{E}(C_{gG}^2|\bm{\mathcal{F}}_{g-1})=\operatorname{E}(C_{gG}^2),~~\operatorname{E}(A_{gG}C_{gG}|\bm{\mathcal{F}}_{g-1})=\operatorname{E}(A_{gG}C_{gG}).$$
Then $S_1=S_3=S_5=0$. Furthermore, we have 
$$\operatorname{P}(|S_1|>\epsilon/6)=0,~~~~\operatorname{P}(|S_3|>\epsilon/6)=0,~~~~\operatorname{P}(|S_5|>\epsilon/6)=0.$$

Next we consider to prove $\operatorname{P}(|S_2|>\epsilon/6)\to0$. Denote $\bm{e}_{[g]}=(\bm{u}_{[g]}^\top, \bm{v}_{[g]}^\top)^\top$ and define
$$\bm{W}^*_{[g,h]}=\begin{bmatrix}
        \bm{0} & \bm{C}_{[h,g]}^\top \\ \bm{C}_{[g,h]}  & \bm{0}
    \end{bmatrix},~~~\bm{W}^*_{[g]}=\begin{bmatrix}
        \bm{0} & (\bm{C}^\top)_{[g]} \\ \bm{C}_{[g]}  & \bm{0}
    \end{bmatrix},~~~\bm{W}^*=\begin{bmatrix}
        \bm{0} & \bm{C}^\top \\ \bm{C}  & \bm{0}
    \end{bmatrix},~~~\bm{M}=\begin{bmatrix}
        \bm{U} & \bm{\Omega}\\
        \bm{\Omega}^\top & \bm{V}
    \end{bmatrix}.$$
Furthermore, we use $\bm{T}_g$ to denote diagonal matrix with ones on the diagonal elements corresponding to indices in clusters $h\geq g$. Define $\bm{T}_g^*=\operatorname{diag}\{\bm{T}_g,\bm{T}_g\}$. Then we have $B_{gG}=\Sigma_n^{-1/2}\sum_{h=1}^{g-1}\bm{e}_{[g]}^\top\bm{W}_{[g,h]}^*\bm{e}_{[h]}$.
Furthermore, we can obtain that
$$\operatorname{E}(B_{gG}^2|\bm{\mathcal{F}}_{g-1})=\Sigma_n^{-1}\sum_{h_1=1}^{g-1}\sum_{h_2=1}^{g-1}\bm{e}_{[h_1]}^\top\bm{W}^*_{[h_1,g]}\bm{M}_g\bm{W}^*_{[g,h_2]}\bm{e}_{[h_2]}.$$
$$\operatorname{E}(B_{gG}^2)=\Sigma_n^{-1}\sum_{h=1}^{g-1}\operatorname{tr}(\bm{W}^*_{[h,g]}\bm{M}_g\bm{W}^*_{[g,h]}\bm{M}_h).$$
Then we have
$$\begin{aligned}
    S_2&=\underbrace{\Sigma_n^{-1}\sum_{g=2}^G\sum_{h_1=1}^{g-1}\sum_{h_2\neq h_1}^{g-1}\bm{e}_{[h_1]}^\top\bm{W}^*_{[h_1,g]}\bm{M}_g\bm{W}^*_{[g,h_2]}\bm{e}_{[h_2]}}_{S_{21}}+\underbrace{\Sigma_n^{-1}\sum_{g=2}^G\sum_{h=1}^{g-1}\operatorname{tr}\Big\{\bm{W}_{[h,g]}^*\bm{M}_g\bm{W}^*_{[g,h]}(\bm{e}_{[h]}\bm{e}_{[h]}^\top-\bm{M}_h)\Big\}}_{S_{22}}.
\end{aligned}$$
For the first term $S_{21}$, by Equation \eqref{eq:A.6}, we have
$$\begin{aligned}
    \operatorname{E}(S_{21}^2)\lesssim&\,\frac{1}{n^2}\sum_{g_1=2}^G\sum_{g_2=2}^G\sum_{h_1\neq h_2}^{g_1}\sum_{h_3\neq h_4}^{g_2}\operatorname{E}(\bm{e}_{[h_1]}^\top\bm{W}^*_{[h_1,g_1]}\bm{M}_{g_1}\bm{W}^*_{[g_1,h_2]}\bm{e}_{[h_2]}\bm{e}_{[h_3]}^\top\bm{W}^*_{[h_3,g_2]}\bm{M}_{g_2}\bm{W}^*_{[g_2,h_4]}\bm{e}_{[h_4]})\\
    =&\,\frac{2}{n^2}\sum_{g_1=2}^G\sum_{g_2=2}^G\sum_{h_1\neq h_2}^{\min\{g_1,g_2\}}\operatorname{tr}(\bm{W}^*_{[h_1,g_1]}\bm{M}_{g_1}\bm{W}^*_{[g_1,h_2]}\bm{M}_{h_2}\bm{W}^*_{[h_2,g_2]}\bm{M}_{g_2}\bm{W}^*_{[g_2,h_1]}\bm{M}_{h_1})\\
    =&\,\frac{2}{n^2}\sum_{h_1=1}^G\sum_{h_2\neq h_1}^G\operatorname{tr}\Big\{(\sum_{g>h_1,h_2}^G\bm{W}^*_{[h_1,g]}\bm{M}_{g}\bm{W}^*_{[g,h_2]})\bm{M}_{h_2}(\sum_{g>h_1,h_2}^G\bm{W}^*_{[h_1,g]}\bm{M}_{g}\bm{W}^*_{[g,h_2]})^\top\bm{M}_{h_1}\Big\}\\
    \lesssim&\, \frac{\widetilde{n}^2}{n^2}\sum_{h_1=1}^G\sum_{h_2<h_1}\operatorname{tr}\Big\{(\sum_{g>h_1}^G\bm{W}^*_{[h_1,g]}\bm{M}_{g}\bm{W}^*_{[g,h_2]})(\sum_{g>h_1}^G\bm{W}^*_{[h_1,g]}\bm{M}_{g}\bm{W}^*_{[g,h_2]})^\top\Big\},
\end{aligned}$$
where the last inequality follows from Assumption \ref{Ass5}. Note that
$$\begin{aligned}
    &\sum_{h_1=1}^G\sum_{h_2<h_1}\operatorname{tr}\Big\{(\sum_{g>h_1}^G\bm{W}^*_{[h_1,g]}\bm{M}_{g}\bm{W}^*_{[g,h_2]})(\sum_{g>h_1}^G\bm{W}^*_{[h_1,g]}\bm{M}_{g}\bm{W}^*_{[g,h_2]})^\top\Big\}\\
    =&\sum_{h_1=1}^G\sum_{h_2<h_1}\operatorname{tr}\left(\bm{W}^*_{[h_1]} \bm{T}_{h_1+1}^{*} \bm{M}\bm{T}_{h_1+1}^{*} \bm{W}^{*\top}_{[h_2]} \bm{W}^*_{[h_2]}\boldsymbol{T}_{h_1+1}^{*} \bm{M} \boldsymbol{T}_{h_1+1}^{*} \boldsymbol{W}^{*\top}_{[h_1]}\right)\\
    =&\sum_{h_1=1}^G\operatorname{tr}\Big\{\bm{W}^*_{[h_1]} \bm{T}_{h_1+1}^{*} \bm{M}\bm{T}_{h_1+1}^{*} (\sum_{h_2<h_1}\bm{W}_{[h_2]}^{*\top} \bm{W}_{[h_2]}^*)\boldsymbol{T}_{h_1+1}^{*} \bm{M} \boldsymbol{T}_{h_1+1}^{*} \boldsymbol{W}_{[h_1]}^{*\top}\Big\}\\
    =&\sum_{h_1=1}^G\operatorname{tr}\Big\{\bm{W}^*_{[h_1]} \bm{T}_{h_1+1}^{*} \bm{M}\bm{T}_{h_1+1}^{*} \bm{W}^*\bm{S}^*_{h_1-1}\bm{W}^*\boldsymbol{T}_{h_1+1}^{*} \bm{M} \boldsymbol{T}_{h_1+1}^{*} \boldsymbol{W}_{[h_1]}^{*\top}\Big\}\\
    \lesssim& \,\widetilde{n}^2\lambda_{\max}(\bm{W}^{*2})\operatorname{tr}\Big\{\sum_{h=1}^G \boldsymbol{W}_{[h]}^{*\top}\bm{W}_{[h]}^*\Big\}= \widetilde{n}^2\lambda_{\max}(\bm{W}^{*2})\operatorname{tr}(\bm{W}^{*2}).
\end{aligned}$$
Here $\bm{S}^*_{h}=\operatorname{diag}\{\bm{S}_{h}, \bm{S}_{h}\}$ and $\bm{S}_{h}$ is a $n \times n$ diagonal matrix with ones on the diagonal
elements corresponding to indices in clusters $g\leq h$. From the definition of $\bm{W}^*$ and Assumption \ref{Ass1}, we have
$$\lambda_{\max}(\bm{W}^{*2})\operatorname{tr}(\bm{W}^{*2})=2\lambda_{\max}(\bm{C}^\top\bm{C})\operatorname{tr}(\bm{C}^\top\bm{C}).$$
From Assumption \ref{Ass1}, we have
\begin{equation}\label{eq:A.12}
\begin{split}
        \operatorname{tr}(\bm{C}^\top\bm{C})&=\operatorname{tr}\!\big[\bm{Q}_W\bm{D}\{\bm{P}-\mathbb{D}(\bm{P})\}\bm{Q}_W\{\bm{P}-\mathbb{D}(\bm{P})\}\bm{D}\bm{Q}_W\big]\\
        &\lesssim \operatorname{tr}\!\big[\{\bm{P}-\mathbb{D}(\bm{P})\}\{\bm{P}-\mathbb{D}(\bm{P})\}\big]\\
        &\leq \operatorname{tr}(\bm{P})+\operatorname{tr}\{\mathbb{D}(\bm{P})^2\}=O(k).
\end{split}
\end{equation}
Furthermore, combined with Equations \eqref{eq:A.7}, \eqref{eq:A.12} and Assumption \ref{Ass2}, we have $\operatorname{E}(S_{21}^2)\lesssim\widetilde{n}^4\cdot k/n^2\to 0$.\\
For the second term $S_{22}$, by Equation \eqref{eq:A.6}, we have
$$\begin{aligned}
\operatorname{E}(S_{22}^2)\lesssim&\frac{1}{n^2}\sum_{h=1}^G\sum_{g,l>h}^G\operatorname{E}\!\Big[\!\operatorname{tr}\!\big\{\bm{W}^*_{[h,g]}\bm{M}_{g}\bm{W}^*_{[g,h]}(\bm{e}_{[h]}\bm{e}_{[h]}^\top-\bm{M}_h)\big\}\operatorname{tr}\!\big\{\bm{W}^*_{[h,l]}\bm{M}_{l}\bm{W}^*_{[l,h]}(\bm{e}_{[h]}\bm{e}_{[h]}^\top-\bm{M}_h)\big\}\Big]\\
=&\frac{1}{n^2}\sum_{h=1}^G\operatorname{vec}\!\Big(\!\sum_{g>h}^G\bm{W}^*_{[h,g]}\bm{M}_{g}\bm{W}^*_{[g,h]}\Big)^\top\!\operatorname{E}\!\big\{\!\operatorname{vec}(\bm{e}_{[h]}\bm{e}_{[h]}^\top-\bm{M}_h)\operatorname{vec}(\bm{e}_{[h]}\bm{e}_{[h]}^\top-\bm{M}_h)^\top\!\big\}\operatorname{vec}\!\Big(\!\sum_{g>h}^G\bm{W}^*_{[h,g]}\bm{M}_{g}\bm{W}^*_{[g,h]}\Big).
\end{aligned}$$
By Assumption \ref{Ass3}, we have
$$\begin{aligned}
    &\lambda_{\max}\Big[\!\operatorname{E}\!\big\{\operatorname{vec}(\bm{e}_{[h]}\bm{e}_{[h]}^\top-\bm{M}_h)\operatorname{vec}(\bm{e}_{[h]}\bm{e}_{[h]}^\top-\bm{M}_h)^\top\big\}\Big]\\
    \leq&\operatorname{E}\!\Big[\lambda_{\max}\big\{\!\operatorname{vec}(\bm{e}_{[h]}\bm{e}_{[h]}^\top-\bm{M}_h)\operatorname{vec}(\bm{e}_{[h]}\bm{e}_{[h]}^\top-\bm{M}_h)^\top\big\}\Big]\\
    =&\operatorname{E}\big\{\!\operatorname{vec}(\bm{e}_{[h]}\bm{e}_{[h]}^\top-\bm{M}_h)^\top\operatorname{vec}(\bm{e}_{[h]}\bm{e}_{[h]}^\top-\bm{M}_h)\big\}\\
    =&\operatorname{E}\!\Big[\!\operatorname{tr}\!\big\{(\bm{e}_{[h]}\bm{e}_{[h]}^\top-\bm{M}_h)^2\big\}\Big]\leq\operatorname{E}\big\{(\bm{e}_{[h]}^\top\bm{e}_{[h]})^2\big\}=\sum_{i,j\in [h]}\operatorname{E}\{(u_i^2+v_i^2)(u_j^2+v_j^2)\}\lesssim n_{h}^2.
\end{aligned}$$
Then we have
$$\begin{aligned}
    \operatorname{E}(S_{22}^2)\lesssim& \,\frac{\widetilde{n}^2}{n^2}\sum_{h=1}^G\operatorname{vec}\!\Big(\sum_{g>h}^G\bm{W}^*_{[h,g]}\bm{M}_{g}\bm{W}^*_{[g,h]}\Big)^\top\operatorname{vec}\!\Big(\sum_{g>h}^G\bm{W}^*_{[h,g]}\bm{M}_{g}\bm{W}^*_{[g,h]}\Big)\\
    =&\,\frac{\widetilde{n}^2}{n^2}\sum_{h=1}^G\operatorname{vec}(\bm{W}_{[h]}^*\bm{T}_{h+1}^*\bm{M}\bm{T}_{h+1}^*\bm{W}_{[h]}^{*\top})^\top\operatorname{vec}(\bm{W}^*_{[h]}\bm{T}_{h+1}^*\bm{M}\bm{T}_{h+1}^*\bm{W}_{[h]}^{*\top})\\
    =&\,\frac{\widetilde{n}^2}{n^2}\sum_{h=1}^G\operatorname{tr}(\bm{W}^*_{[h]}\bm{T}_{h+1}^*\bm{M}\bm{T}_{h+1}^*\bm{W}_{[h]}^{*\top}\bm{W}^*_{[h]}\bm{T}_{h+1}^*\bm{M}\bm{T}_{h+1}^*\bm{W}_{[h]}^{*\top})\\
    \lesssim&\,\frac{\widetilde{n}^2}{n^2}\sum_{h=1}^G\|\bm{W}_{[h]}^{*\top}\bm{W}_{[h]}^*\|_F^2\|\bm{T}_{h+1}^*\|_2^2\|\bm{M}\|_2^2\|\bm{T}_{h+1}^*\|_2^2\\
    \lesssim& \,\frac{\widetilde{n}^4}{n^2}\sum_{h=1}^G\|\bm{W}_{[h]}^{*\top}\bm{W}^*_{[h]}\|_F^2.
\end{aligned}$$
From Equation \eqref{eq:A.7}, we have $\lambda_{\max}(\bm{C}_{[h]}^\top\bm{C}_{[h]})=\lambda_{\max}\big\{(\bm{C}\bm{C}^\top)_{[h,h]}\big\}\leq\lambda_{\max}\big(\bm{C}^\top\bm{C}\big)=O(1)$.
Similarly, we can obtain that $\lambda_{\max}\{(\bm{C}^\top)_{[h]}^\top(\bm{C}^\top)_{[h]}\}=O(1)$. 
Then from Equation \eqref{eq:A.12}, we have
\begin{equation*}
    \begin{split}
        \sum_{h=1}^G\|\bm{W}_{[h]}^{*\top}\bm{W}_{[h]}^*\|_F^2&=\sum_{h=1}^G\operatorname{tr}(\bm{C}_{[h]}^\top\bm{C}_{[h]}\bm{C}_{[h]}^\top\bm{C}_{[h]})+\sum_{h=1}^G\operatorname{tr}\{(\bm{C}^\top)_{[h]}^\top(\bm{C}^\top)_{[h]}(\bm{C}^\top)_{[h]}^\top(\bm{C}^\top)_{[h]}\}\\
    &\lesssim\sum_{h=1}^G\operatorname{tr}(\bm{C}_{[h]}^\top\bm{C}_{[h]})+\sum_{h=1}^G\operatorname{tr}\{(\bm{C}^\top)_{[h]}^\top(\bm{C}^\top)_{[h]}\}\lesssim\operatorname{tr}(\bm{C}^\top\bm{C})=O(k).
    \end{split}
\end{equation*}
Then by Assumption \ref{Ass2}, we can conclude that $\operatorname{E}(S_{22}^2)\lesssim\widetilde{n}^4\cdot k/n^2\to 0$.
By Markov's inequality, we have
$$\begin{aligned}
    \operatorname{P}(|S_2|>\epsilon/6)&\lesssim\operatorname{E}(S_{21}^2)+\operatorname{E}(S_{22}^2)\to 0.
\end{aligned}$$

Next we are going to prove $\operatorname{P}(|S_4|>\epsilon/6)\to 0$. It's easy to see that $\operatorname{E}(A_{gG}B_{gG})=0$. Meanwhile,
$$\begin{aligned}
    \operatorname{E}(A_{gG}B_{gG}|\bm{\mathcal{F}}_{g-1})=\Sigma_n^{-1}\sum_{h=1}^{g-1}\bm{\Pi}^\top\widetilde{\bm{Z}}_{[g]}^\top\bm{U}_g\bm{C}_{[h,g]}^\top\bm{v}_h+\Sigma_n^{-1}\sum_{h=1}^{g-1}\bm{\Pi}^\top\widetilde{\bm{Z}}^\top_{[g]}\bm{\Omega}_g\bm{C}_{[g,h]}\bm{u}_h.
\end{aligned}$$
Then we can obtain that
$$\begin{aligned}
    S_4=\underbrace{2\Sigma_n^{-1}\sum_{g=2}^G\sum_{h=1}^{g-1}\bm{\Pi}^\top\widetilde{\bm{Z}}_{[g]}^\top\bm{U}_g\bm{C}_{[h,g]}^\top\bm{v}_h}_{S_{41}}+\underbrace{2\Sigma_n^{-1}\sum_{g=2}^G\sum_{h=1}^{g-1}\bm{\Pi}^\top\widetilde{\bm{Z}}^\top_{[g]}\bm{\Omega}_g\bm{C}_{[g,h]}\bm{u}_h}_{S_{42}}.
\end{aligned}$$
For the first term $S_{41}$, by Equation \eqref{eq:A.6}, we have
$$\begin{aligned}
\operatorname{E}(S_{41}^2)\lesssim&\,\frac{1}{n^2}\sum_{g_1,g_2=2}^G\sum_{h<g_1,g_2}\bm{\Pi}^\top\widetilde{\bm{Z}}_{[g_1]}^\top\bm{U}_{g_1}\bm{C}_{[h,g_1]}^\top\bm{V}_h\bm{C}_{[h,g_2]}\bm{U}_{g_2}\widetilde{\bm{Z}}_{[g_2]}\bm{\Pi}\\
    \lesssim&\,\frac{\widetilde{n}}{n^2}\sum_{h=1}^G\sum_{g_1,g_2>h}^G\bm{\Pi}^\top\widetilde{\bm{Z}}_{[g_1]}^\top\bm{U}_{g_1}\bm{C}_{[h,g_1]}^\top\bm{C}_{[h,g_2]}\bm{U}_{g_2}\widetilde{\bm{Z}}_{[g_2]}\bm{\Pi}\\
    \lesssim&\,\frac{\widetilde{n}}{n^2}\sum_{h=1}^G\bm{\Pi}^\top\widetilde{\bm{Z}}^\top\bm{U}\bm{T}_{h+1}\bm{C}_{[h]}^\top\bm{C}_{[h]}\bm{T}_{h+1}\bm{U}\widetilde{\bm{Z}}\bm{\Pi}\\
    \lesssim&\,\frac{\widetilde{n}^3}{n^2}\,\bm{\Pi}^\top\widetilde{\bm{Z}}^\top\widetilde{\bm{Z}}\bm{\Pi}\cdot\Big\|\sum_{h=1}^G\bm{T}_{h+1}\bm{C}_{[h]}^\top\bm{C}_{[h]}\bm{T}_{h+1}\Big\|_F\\
    \lesssim&\,\frac{\widetilde{n}^3}{n}\Big\|\sum_{h=1}^G\bm{T}_{h+1}\bm{C}_{[h]}^\top\bm{C}_{[h]}\bm{T}_{h+1}\Big\|_F=\,\frac{\widetilde{n}^3}{n}\|\bm{L}^\top\bm{L}\|_F.
\end{aligned}$$
Here $\bm{L}$ is the lower block triangular matrix of $\bm{C}$ with $\bm{L}_{[g,h]}=\bm{C}_{[g,h]}\bm{1}\{g>h\}$. By Lemma \ref{lemma1}, we have
\begin{equation}\label{eq:A.13}
    \|\bm{L}^\top\bm{L}\|_F\lesssim\sqrt{\operatorname{tr}(\bm{C}\bm{C}^\top\bm{C}\bm{C}^\top)}\leq\sqrt{\operatorname{tr}(\bm{C}^\top\bm{C})\lambda_{\max}(\bm{C}^\top\bm{C})}=O(\sqrt{k}),
\end{equation}
where the last equality follows from Equations \eqref{eq:A.7} and \eqref{eq:A.12}. As a result, by Assumption \ref{Ass2}, we have
$$\operatorname{E}(S_{41}^2)\lesssim\frac{\widetilde{n}^3\sqrt{k}}{n}\leq\sqrt{\frac{\widetilde{n}^6}{n}}\to 0.$$
Similarly, we can prove that $\operatorname{E}(S_{42}^2)\to 0$. By Markov's inequality, we have
$$\begin{aligned}
    \operatorname{P}(|S_4|>\epsilon/6)&\lesssim\operatorname{E}(S_{41}^2)+\operatorname{E}(S_{42}^2)\to 0.
\end{aligned}$$

Finally, we are going to prove $\operatorname{P}(|S_6|>\epsilon/6)\to 0$. It is easy to see that $\operatorname{E}(B_{gG}C_{gG})=0$. Meanwhile,
$$\begin{aligned}
    \operatorname{E}(B_{gG}C_{gG}|\bm{\mathcal{F}}_{g-1})=\Sigma_n^{-1}\sum_{h=1}^{g-1}\operatorname{E}(m_g\bm{u}_{[g]}^\top)\bm{C}_{[h,g]}^\top\bm{v}_{[h]}+\Sigma_n^{-1}\sum_{h=1}^{g-1}\operatorname{E}(m_g\bm{v}_{[g]}^\top)\bm{C}_{[g,h]}\bm{u}_{[h]}.
\end{aligned}$$
Then we can obtain that
$$\begin{aligned}
    S_6=\underbrace{2\Sigma_n^{-1}\sum_{g=2}^G\sum_{h=1}^{g-1}\operatorname{E}(m_g\bm{u}_{[g]}^\top)\bm{C}_{[h,g]}^\top\bm{v}_{[h]}}_{S_{61}}+\underbrace{2\Sigma_n^{-1}\sum_{g=2}^G\sum_{h=1}^{g-1}\operatorname{E}(m_g\bm{v}_{[g]}^\top)\bm{C}_{[g,h]}\bm{u}_{[h]}}_{S_{62}}.
\end{aligned}$$
For the first term $S_{61}$, by Equation \eqref{eq:A.6}, we have
$$\begin{aligned}
\operatorname{E}(S_{61}^2)\lesssim&\,\frac{1}{n^2}\sum_{g_1,g_2=2}^G\sum_{h<g_1,g_2}\operatorname{E}(m_{g_1}\bm{u}_{[g_1]}^\top)\bm{C}_{[h,g_1]}^\top\bm{V}_h\bm{C}_{[h,g_2]}\operatorname{E}(m_{g_2}\bm{u}_{[g_2]}^\top)^\top\\
    \lesssim&\,\frac{\widetilde{n}}{n^2}\sum_{h=1}^G\sum_{g_1,g_2>h}^G\operatorname{E}(m_{g_1}\bm{u}_{[g_1]}^\top)\bm{C}_{[h,g_1]}^\top\bm{C}_{[h,g_2]}\operatorname{E}(m_{g_2}\bm{u}_{[g_2]}^\top)^\top\\
    \lesssim&\,\frac{\widetilde{n}}{n^2}\sum_{h=1}^G\bm{\eta}^\top\bm{T}_{h+1}\bm{C}_{[h]}^\top\bm{C}_{[h]}\bm{T}_{h+1}\bm{\eta}\\
    \lesssim&\frac{\widetilde{n}}{n^2}\cdot\|\bm{\eta}\bm{\eta}^\top\|_2\|\bm{L}^\top\bm{L}\|_F,
\end{aligned}$$
where $\bm{\eta}=\{\operatorname{E}(m_1\bm{u}_{[1]}^\top), \cdots,\operatorname{E}(m_G\bm{u}_{[G]}^\top)\}^\top$. Note that $\operatorname{E}(m_g\bm{u}_{[g]}^\top)=\operatorname{E}(\bm{v}_{[g]}^\top\bm{C}_{[g,g]}\bm{u}_{[g]}\bm{u}_{[g]}^\top)$.
$$\begin{aligned}
    \|\bm{\eta}\bm{\eta}^\top\|_2&=\sum_{g=1}^G\Big\{\operatorname{E}(\bm{v}_{[g]}^\top\bm{C}_{[g,g]}\bm{u}_{[g]}\bm{u}_{[g]}^\top)\Big\}\Big\{\operatorname{E}(\bm{v}_{[g]}^\top\bm{C}_{[g,g]}\bm{u}_{[g]}\bm{u}_{[g]}^\top)\Big\}^\top\\
    &\leq\sum_{g=1}^G\Big\|\operatorname{E}(\bm{v}_{[g]}^\top\bm{C}_{[g,g]}\bm{u}_{[g]}\bm{u}_{[g]}^\top)\Big\|_F^2.
\end{aligned}$$
Note that 
$$\begin{aligned}
    \Big\|\operatorname{E}(\bm{v}_{[g]}^\top\bm{C}_{[g,g]}\bm{u}_{[g]}\bm{u}_{[g]}^\top)\Big\|_F&\leq\operatorname{E}\Big\|\bm{v}_{[g]}^\top\bm{C}_{[g,g]}\bm{u}_{[g]}\bm{u}_{[g]}^\top\Big\|_F\\
    &=\operatorname{E}\big(|\bm{v}_{[g]}^\top\bm{C}_{[g,g]}\bm{u}_{[g]}|\cdot\|\bm{u}_{[g]}\|_2\big)\leq \|\bm{C}_{[g,g]}\|_F\operatorname{E}\big(\|\bm{u}_{[g]}\|_2^2\|\bm{v}_g\|_2\big).
\end{aligned}$$
Then by Assumption \ref{Ass3}, we have 
$$\begin{aligned}
    \operatorname{E}\big(\|\bm{u}_{[g]}\|_2^2\|\bm{v}_g\|_2\big)&\leq\sqrt{\operatorname{E}(\|\bm{u}_{[g]}\|_2^4)}\cdot\sqrt{\operatorname{E}(\|\bm{v}_{[g]}\|_2^2)}=\sqrt{\sum_{i,j\in[g]}\operatorname{E}(u_i^2u_j^2)}\cdot\sqrt{\sum_{i\in[g]}\operatorname{E}(v_i^2)}=O(\sqrt{\widetilde{n}^3}).
\end{aligned}$$
Then by Equation \eqref{eq:A.5}, we can obtain that
$$\|\bm{\eta}\bm{\eta}^\top\|_2\leq \widetilde{n}^3\sum_{g=1}^G\|\bm{C}_{[g,g]}\|_F^2=\widetilde{n}^3\|\mathbb{D}(\bm{C})\|_F^2\lesssim\widetilde{n}^3w.$$
Combined with Equation \eqref{eq:A.13} and Assumption \ref{Ass2}, we have
$$\begin{aligned}
    \operatorname{E}(S_{61}^2)\lesssim\frac{\widetilde{n}^4w\sqrt{k}}{n^2}\leq\sqrt{\frac{\widetilde{n}^6}{n}}\to 0.
\end{aligned}$$
Similarly, we can prove that $\operatorname{E}(S_{62}^2)\to 0$.
By Markov's inequality, we have
$$\begin{aligned}
    \operatorname{P}(|S_6|>\epsilon/6)&\lesssim\operatorname{E}(S_{61}^2)+\operatorname{E}(S_{62}^2)\to 0.
\end{aligned}$$
Then from Equation \eqref{eq:A.11}, we can conclude that the conditional variance convergence condition \eqref{eq:A.9} holds.

\textbf{Proof of the Lyapunov condition \eqref{eq:A.10}}. From Jensen's inequality, we have
$$\begin{aligned}
    &\sum_{g=2}^G\mathbb{\operatorname{E}}(y_{gG}^4)\lesssim\sum_{g=2}^G\mathbb{\operatorname{E}}(A_{gG}^4)+\sum_{g=2}^G\mathbb{\operatorname{E}}(B_{gG}^4)+\sum_{g=2}^G\mathbb{\operatorname{E}}(C_{gG}^4).
\end{aligned}$$

First, we consider to prove $\sum_{g=2}^G\mathbb{\operatorname{E}}(A_{gG}^4)\to 0$. By Equation \eqref{eq:A.6}, we have
$$\begin{aligned}
\sum_{g=2}^G\mathbb{\operatorname{E}}(A_{gG}^4)\lesssim&\,\frac{1}{n^2}\sum_{g=2}^G\operatorname{E}\left(\bm{\Pi}^\top\widetilde{\bm{Z}}_{[g]}^\top\bm{u}_{[g]}\bm{u}_{[g]}^\top\widetilde{\bm{Z}}_{[g]}\bm{\Pi}\bm{\Pi}^\top\widetilde{\bm{Z}}_{[g]}^\top\bm{u}_{[g]}\bm{u}_{[g]}^\top\widetilde{\bm{Z}}_{[g]}\bm{\Pi}\right)\\
    =&\,\frac{1}{n^2}\sum_{g=2}^G\operatorname{E}\left\{\operatorname{tr}\!\big(\widetilde{\bm{Z}}_{[g]}\bm{\Pi}\bm{\Pi}^\top\widetilde{\bm{Z}}_{[g]}^\top\bm{u}_{[g]}\bm{u}_{[g]}^\top\widetilde{\bm{Z}}_{[g]}\bm{\Pi}\bm{\Pi}^\top\widetilde{\bm{Z}}_{[g]}^\top\bm{u}_{[g]}\bm{u}_{[g]}^\top\big)\right\}\\
    =&\,\frac{1}{n^2}\sum_{g=2}^G\operatorname{tr}\!\left[\big\{(\widetilde{\bm{Z}}_{[g]}\bm{\Pi}\bm{\Pi}^\top\widetilde{\bm{Z}}_{[g]}^\top)\otimes(\widetilde{\bm{Z}}_{[g]}\bm{\Pi}\bm{\Pi}^\top\widetilde{\bm{Z}}_{[g]}^\top)\big\}\operatorname{E}\!\big\{\!\operatorname{vec}(\bm{u}_{[g]}\bm{u}_{[g]}^\top)\operatorname{vec}(\bm{u}_{[g]}\bm{u}_{[g]}^\top)^\top\big\}\right]\\
    \leq&\,\frac{1}{n^2}\sum_{g=2}^G\|\widetilde{\bm{Z}}_{[g]}\bm{\Pi}\bm{\Pi}^\top\widetilde{\bm{Z}}_{[g]}^\top\|_F^2\cdot\operatorname{E}(\|\bm{u}_{[g]}\|_F^4).
\end{aligned}$$
By Assumption \ref{Ass3}, we have
$$\begin{aligned}
    \operatorname{E}(\|\bm{u}_{[g]}\|_F^4)=\sum_{i,j\in[g]}\operatorname{E}(u_i^2u_j^2)=O(n_g^2).
\end{aligned}$$
Then by Assumptions \ref{Ass2} and \ref{Ass4}, we can obtain that
$$\begin{aligned}
    \sum_{g=2}^G\operatorname{E}(A_{gG}^4)&\lesssim \,\frac{\widetilde{n}^2}{n^2}\sum_{g=2}^G\|\widetilde{\bm{Z}}_{[g]}\bm{\Pi}\bm{\Pi}^\top\widetilde{\bm{Z}}_{[g]}^\top\|_F^2\lesssim \,\frac{\widetilde{n}^3}{n^2}\sum_{g=1}^G\bm{\Pi}^\top\widetilde{\bm{Z}}_{[g]}^\top\widetilde{\bm{Z}}_{[g]}\bm{\Pi}= \frac{\widetilde{n}^3}{n}\to 0.
\end{aligned}$$

Next, we consider to prove $\sum_{g=2}^G\mathbb{\operatorname{E}}(B_{gG}^4)\to 0$. By Equation \eqref{eq:A.6}, we have 
$$\begin{aligned}
    \sum_{g=2}^G\operatorname{E}(B_{gG}^4)&\lesssim \,\underbrace{\frac{1}{n^2}\sum_{g=2}^G\operatorname{E}\Big\{\Big(\sum_{h=1}^{g-1}\bm{v}_{[g]}^\top\bm{C}_{[g,h]}\bm{u}_{[h]}\Big)^4\Big\}}_{B_1}+\underbrace{\frac{1}{n^2}\sum_{g=2}^G\operatorname{E}\Big\{\Big(\sum_{h=1}^{g-1}\bm{v}_{[h]}^\top\bm{C}_{[h,g]}\bm{u}_{[g]}\Big)^4\Big\}}_{B_2}.
\end{aligned}$$
For the first term $B_1$, by Assumption \ref{Ass2}, we have

$$\begin{aligned}
    B_1\lesssim&\,\frac{1}{n^2}\sum_{g=2}^G\sum_{h_1,h_2< g}\operatorname{E}\!\left(\bm{v}_{[g]}^\top\bm{C}_{[g,h_1]}\bm{u}_{[h_1]}\bm{u}_{[h_1]}^\top\bm{C}_{[g,h_1]}^\top\bm{v}_{[g]}\bm{v}_{[g]}^\top\bm{C}_{[g,h_2]}\bm{u}_{[h_2]}\bm{u}_{[h_2]}^\top\bm{C}_{[g,h_2]}^\top\bm{v}_{[g]}\right)\\
    \leq&\,\frac{1}{n^2}\sum_{g=2}^G\sum_{h_1,h_2< g}\|\bm{C}_{[g,h_1]}\|_F^2\|\bm{C}_{[g,h_2]}\|_F^2\operatorname{E}(\|\bm{v}_{[g]}\|_F^4)\operatorname{E}(\|\bm{u}_{[h_1]}\|_F^2\|\bm{u}_{[h_2]}\|_F^2)\\
    \lesssim&\,\frac{\widetilde{n}^4}{n^2}\sum_{g=1}^G\sum_{h_1,h_2=1}^G\|\bm{C}_{[g,h_1]}\|_F^2\|\bm{C}_{[g,h_2]}\|_F^2\\
    =&\,\frac{\widetilde{n}^4}{n^2}\sum_{g=1}^G\operatorname{tr}^2\{(\bm{C}^\top\bm{C})_{[g,g]}\}\lesssim\frac{\widetilde{n}^5}{n^2}\operatorname{tr}(\bm{C}^\top\bm{C})\lesssim\frac{\widetilde{n}^5k}{n^2}\to0.
\end{aligned}$$
Here the third inequality holds because by Assumption \ref{Ass3},
$$\begin{aligned}
    &\operatorname{E}(\|\bm{v}_{[g]}\|_F^4)=\sum_{i,j\in[g]}\operatorname{E}(v_i^2v_j^2)=O(n_g^2).\\
    &\operatorname{E}(\|\bm{u}_{[g]}\|_F^2\|\bm{u}_{[h]}\|_F^2)\lesssim\operatorname{E}(\|\bm{u}_{[g]}\|_F^4)+\operatorname{E}(\|\bm{u}_{[h]}\|_F^4)=O(n_g^2+n_h^2).
\end{aligned}$$
The fourth inequality holds because by Equation \eqref{eq:A.7},
$$\sum_{g=1}^G\operatorname{tr}^2\{(\bm{C}^\top\bm{C})_{[g,g]}\}\leq \widetilde{n}\lambda_{\max}(\bm{C}^\top\bm{C})\operatorname{tr}(\bm{C}^\top\bm{C})\lesssim\widetilde{n}\operatorname{tr}(\bm{C}^\top\bm{C}).$$
Similarly, we can prove that $B_2\to 0$. Then $\sum_{g=2}^G\operatorname{E}(B_{gG}^4)\to 0$.

Finally, we consider to prove $\sum_{g=2}^G\mathbb{\operatorname{E}}(C_{gG}^4)\to 0$. By Equation \eqref{eq:A.6}, we have 
$$\begin{aligned}
\sum_{g=2}^G\operatorname{E}(C_{gG}^4)\lesssim\,\frac{1}{n^2}\sum_{g=2}^G\operatorname{E}(m_g^4)\lesssim\,\frac{1}{n^2}\sum_{g=2}^G\operatorname{E}\{(\bm{v}_{[g]}^\top\bm{C}_{[g,g]}\bm{u}_{[g]})^4\}\leq\,\frac{1}{n^2}\sum_{g=1}^G\|\bm{C}_{[g,g]}\|_F^4\operatorname{E}\!\Big\{\|\bm{v}_{[g]}\|_F^4\|\bm{u}_{[g]}\|_F^4\Big\}.
\end{aligned}$$
By Assumption \ref{Ass3}, we have
$$\begin{aligned}
   \operatorname{E}\Big\{\|\bm{u}_{[g]}\|_F^4\|\bm{v}_{[g]}\|_F^4\Big\}=\operatorname{E}\Big\{\big(\sum_{i\in[g]}u_i^2\big)^2\big(\sum_{i\in[g]}v_i^2\big)^2\Big\}
   \leq n_g^2\operatorname{E}\Big\{\sum_{i,j\in[g]}u_i^4v_j^4\Big\}\lesssim n_g^4.
\end{aligned}$$
In addition, by Equation \eqref{eq:A.12}, we have
$$\sum_{g=1}^G\|\bm{C}_{[g,g]}\|_F^4\leq\sum_{g=1}^G\!\Big(\!\sum_{h=1}^G\big\|\bm{C}_{[g,h]}\big\|_F^2\Big)^2\lesssim \sum_{g=1}^G\operatorname{tr}^2\{(\bm{C}^\top\bm{C})_{[g,g]}\}\lesssim \widetilde{n}\operatorname{tr}(\bm{C}^\top\bm{C})=O(\widetilde{n}k).$$
Then by Assumption \ref{Ass2}, we have $\sum_{g=2}^G\operatorname{E}(C_{gG}^4)\lesssim {\widetilde{n}^5k}/{n^2}\to 0.$ Then the Lyapunov condition \eqref{eq:A.10} holds, which completes the proof of Equation \eqref{eq:A.3}.

\textbf{We next consider to prove Equation \eqref{eq:A.4}.} Note that
$$\begin{aligned}
    \operatorname{E}(\bm{x}^\top\bm{C}\bm{u})=\operatorname{E}(\bm{v}^\top\bm{C}\bm{u})=&\operatorname{E}\!\big[\bm{v}^\top(\bm{I}-\bm{P}_w)\{\bm{P}-\mathbb{D}(\bm{P})\}\bm{D}(\bm{I}-\bm{P}_w)\bm{u}\big]\\
    =&\underbrace{\operatorname{E}\!\big[\bm{v}^\top\{\bm{P}-\mathbb{D}(\bm{P})\}\bm{D}\bm{u}\big]}_{=0}-\underbrace{\operatorname{E}\!\big[\bm{v}^\top\bm{P}_w\{\bm{P}-\mathbb{D}(\bm{P})\}\bm{D}\bm{u}\big]}_{C_1}\\
    &-\underbrace{\operatorname{E}\!\big[\bm{v}^\top\{\bm{P}-\mathbb{D}(\bm{P})\}\bm{D}\bm{P}_w\bm{u}\big]}_{C_2}+\underbrace{\operatorname{E}\!\big[\bm{v}^\top\bm{P}_w\{\bm{P}-\mathbb{D}(\bm{P})\}\bm{D}\bm{P}_w\bm{u}\big]}_{C_3}.
\end{aligned}$$
Similar to the proof of $\operatorname{E}(|A_{42}|)=O(\widetilde{n}w)$, $\operatorname{E}(|A_{43}|)=O(\widetilde{n}w)$ and $\operatorname{E}(|A_{44}|)=O(\widetilde{n}w)$, we can obtain that
$$\begin{aligned}
    &|C_1|\leq\operatorname{E}\!\big[|\bm{v}^\top\bm{P}_w\{\bm{P}-\mathbb{D}(\bm{P})\}\bm{D}\bm{u}|\big]=O(\widetilde{n}w),\\
    &|C_2|\leq\operatorname{E}\!\big[|\bm{v}^\top\{\bm{P}-\mathbb{D}(\bm{P})\}\bm{D}\bm{P}_w\bm{u}|\big]=O(\widetilde{n}w),\\
    &|C_3|\leq\operatorname{E}\!\big[|\bm{v}^\top\bm{P}_w\{\bm{P}-\mathbb{D}(\bm{P})\}\bm{D}\bm{P}_w\bm{u}|\big]=O(\widetilde{n}w).
\end{aligned}$$
Then by Equation \eqref{eq:A.6}, we have
$$\begin{aligned}
    \Sigma_n^{-1/2}\operatorname{E}(\bm{x}^\top\bm{C}\bm{u})\lesssim\frac{\widetilde{n}w}{\sqrt{n}}=\sqrt{\frac{\widetilde{n}^2w^2}{n}}\to 0,
\end{aligned}$$
which completes the proof of Equation \eqref{eq:A.4}. Then Theorem \ref{theo2} holds.
\end{proof}

\setcounter{equation}{0}
\section{Proof of Theorem \ref{theo3}}\label{C}
\begin{proof}
By Equation \eqref{eq:A.2} and Lemma \ref{lemma2}, we have
$$\begin{aligned}
    \frac{\widehat{V}}{V_n}=\frac{\widehat{\Gamma}^{-1}\widehat{\Sigma}\widehat{\Gamma}^{-1}}{\Gamma_n^{-1}\Sigma_n\Gamma_n^{-1}}=\Big(\frac{\Gamma_n}{\widehat{\Gamma}}\Big)^2\cdot\frac{\Sigma_n^\circ}{\Sigma_n}\cdot\frac{\widehat{\Sigma}}{\Sigma_n^\circ}=\frac{\widehat{\Sigma}}{\Sigma_n^\circ}\{1+o_p(1)\}.
\end{aligned}$$
Then it suffices to prove that $\widehat{\Sigma}/\Sigma_n^\circ\xrightarrow{p}1 $. By Lemma \ref{lemma2} and Equation \eqref{eq:A.6}, we have
$$\begin{aligned}
    \frac{|\widehat{\Sigma}-\Sigma_n^\circ|}{\Sigma_n^\circ}=\frac{|\widehat{\Sigma}-\Sigma_n^\circ|}{\Sigma_n}\cdot\frac{\Sigma_n}{\Sigma_n^\circ}\lesssim\frac{|\widehat{\Sigma}-\Sigma_n^\circ|}{n}.
\end{aligned}$$
Then it suffices to prove that $\widehat{\Sigma}-\Sigma_n^\circ=o_p(n)$. We decompose the proof of $\widehat{\Sigma}-\Sigma_n^\circ=o_p(n)$ into two components: $\widehat{\Sigma}-\widetilde{\Sigma}=o_p(n)$ and $\widetilde{\Sigma}-\Sigma_n^\circ=o_p(n)$. Here
$$\widetilde{\Sigma}=\sum_{h=1}^G\Big(\sum_{g\neq h}^G\bm{x}_{[g]}^\top\bm{C}_{[g,h]}\bm{u}_{[h]}\Big)^2+\sum_{g=1}^G\sum_{h\neq g}^G\bm{x}_{[g]}^\top\bm{C}_{[g,h]}\bm{u}_{[h]}\bm{x}_{[h]}^\top\bm{C}_{[h,g]}\bm{u}_{[g]}.$$

\textbf{We first consider to prove $\widehat{\Sigma}-\widetilde{\Sigma}=o_p(n)$.} Denote $\bm{d}=\widehat{\bm{u}}-\bm{u}$ and $\Delta=\widehat{\beta}^{\mathrm{CJIVE}}-\beta$. Then we have
\begin{equation}\label{eq:A.14}
    \bm{d}=\bm{Q}_w(y-\bm{x}\widehat{\beta}^{\mathrm{CJIVE}})-\bm{u}=\bm{Q}_w(\bm{W}\bm{\gamma}+\bm{u}-\bm{x}\Delta)-\bm{u}=-\bm{P}_w\bm{u}-\bm{Q}_w\bm{x}\Delta.
\end{equation}
Note that
$$\begin{aligned}
    \widehat{\Sigma}-\widetilde{\Sigma}=&\underbrace{\sum_{h=1}^G\Big(\sum_{g\neq h}^G\bm{x}_{[g]}^\top\bm{C}_{[g,h]}\widehat{\bm{u}}_{[h]}\Big)^2-\sum_{h=1}^G\Big(\sum_{g\neq h}^G\bm{x}_{[g]}^\top\bm{C}_{[g,h]}\bm{u}_{[h]}\Big)^2}_{E_1}\\
    &+\underbrace{\sum_{g=1}^G\sum_{h\neq g}^G\bm{x}_{[g]}^\top\bm{C}_{[g,h]}\widehat{\bm{u}}_{[h]}\bm{x}_{[h]}^\top\bm{C}_{[h,g]}\widehat{\bm{u}}_{[g]}-\sum_{g=1}^G\sum_{h\neq g}^G\bm{x}_{[g]}^\top\bm{C}_{[g,h]}\bm{u}_{[h]}\bm{x}_{[h]}^\top\bm{C}_{[h,g]}\bm{u}_{[g]}}_{E_2}.
\end{aligned}$$

For the first term $E_1$, by Cauchy's inequality, we have
$$\begin{aligned}
    |E_1|&=\Bigg|\sum_{h=1}^G\Big\{\Big(\sum_{g\neq h}^G\bm{x}_{[g]}^\top\bm{C}_{[g,h]}\bm{d}_{[h]}\Big)\Big(\sum_{g\neq h}^G\bm{x}_{[g]}^\top\bm{C}_{[g,h]}\bm{d}_{[h]}+2\sum_{g\neq h}^G\bm{x}_{[g]}^\top\bm{C}_{[g,h]}\bm{u}_{[h]}\Big)\Big\}\Bigg|\\
    &\leq\sum_{h=1}^G\Big(\sum_{g\neq h}^G\bm{x}_{[g]}^\top\bm{C}_{[g,h]}\bm{d}_{[h]}\Big)^2+2\Bigg|\sum_{h=1}^G\Big\{\Big(\sum_{g\neq h}^G\bm{x}_{[g]}^\top\bm{C}_{[g,h]}\bm{d}_{[h]}\Big)\Big(\sum_{g\neq h}^G\bm{x}_{[g]}^\top\bm{C}_{[g,h]}\bm{u}_{[h]}\Big)\Big\}\Bigg|\\
    &\lesssim\sum_{h=1}^G\Big(\sum_{g\neq h}^G\bm{x}_{[g]}^\top\bm{C}_{[g,h]}\bm{d}_{[h]}\Big)^2+\sqrt{\sum_{h=1}^G\Big(\sum_{g\neq h}^G\bm{x}_{[g]}^\top\bm{C}_{[g,h]}\bm{d}_{[h]}\Big)^2}\cdot\sqrt{\sum_{h=1}^G\Big(\sum_{g\neq h}^G\bm{x}_{[g]}^\top\bm{C}_{[g,h]}\bm{u}_{[h]}\Big)^2}\\
    &=:E_{11}+\sqrt{E_{11}E_{12}}.
\end{aligned}$$

Furthermore, for $E_{11}$, define $\bm{r}_h=\sum_{g\neq h}^G\bm{x}_{[g]}^\top\bm{C}_{[g,h]}$, $\ell_h=\operatorname{tr}\{(\bm{P}_w)_{[h,h]}\}$. Then we have
$$\begin{aligned}
    E_{11}=\sum_{h=1}^G(\bm{r}_h\bm{d}_{[h]})^2\lesssim\underbrace{\sum_{h=1}^G\Big\{\bm{r}_h(\bm{P}_w\bm{u})_{[h]}\Big\}^2}_{E_{111}}+\Delta^2\underbrace{\sum_{h=1}^G\Big\{\bm{r}_h(\bm{Q}_w\bm{x})_{[h]}\Big\}^2}_{E_{112}}.
\end{aligned}$$
For the first part $E_{111}$, by Cauchy's inequality, we have
$$\begin{aligned}
    \operatorname{E}(E_{111})\leq\sum_{h=1}^G\Big\{\!\operatorname{E}\|\bm{r}_h\|_2^4\Big\}^{1/2}\Big\{\!\operatorname{E}\|(\bm{P}_w)_{[h]}\bm{u}\|_2^4\Big\}^{1/2}\lesssim\widetilde{n}\sum_{h=1}^G\ell_h\Big\{\!\operatorname{E}\|\bm{r}_h\|_2^4\Big\}^{1/2},
\end{aligned}$$
where the last inequality follows because of Lemma~\ref{lemma3}. In addition, note that
$$\begin{aligned}
    \operatorname{E}\|\bm{r}_h\|_2^4&\lesssim\Big\|\sum_{g\neq h}^G\bm{C}_{[g,h]}^\top(\bm{Z}_{[g]}\bm{\Pi}+\bm{W}_{[g]}\bm{\delta})\Big\|_2^4+\operatorname{E}\Big\|\sum_{g\neq h}^G\bm{C}_{[g,h]}^\top\bm{v}_{[g]}\Big\|_2^4.
\end{aligned}$$
Note that $\bm{C}^\top(\bm{Z}\bm{\Pi}+\bm{W}\bm{\delta})=\bm{Q}_w\bm{D}\{\bm{P}-\mathbb{D}(\bm{P})\}\widetilde{\bm{Z}}\bm{\Pi}=\widetilde{\bm{Z}}\bm{\Pi}$, then we have
$$\begin{aligned}
    \sum_{g\neq h}^G\bm{C}_{[g,h]}^\top(\bm{Z}_{[g]}\bm{\Pi}+\bm{W}_{[g]}\bm{\delta})&=\{\bm{C}^\top(\bm{Z}\bm{\Pi}+\bm{W}\bm{\delta})\}_{[h]}-\bm{C}_{[h,h]}^\top(\bm{Z}_{[h]}\bm{\Pi}+\bm{W}_{[h]}\bm{\delta})\\
    &=\widetilde{\bm{Z}}_{[h]}\bm{\Pi}-\bm{C}_{[h,h]}^\top(\bm{Z}_{[h]}\bm{\Pi}+\bm{W}_{[h]}\bm{\delta}).
\end{aligned}$$
Then by Assumption \ref{Ass4} and $\|\bm{C}_{[h,h]}\|_2\leq\|\bm{C}\|_2=O(1)$ by Equation~\eqref{eq:A.7}, we have
$$\begin{aligned}
    \Big\|\sum_{g\neq h}^G\bm{C}_{[g,h]}^\top(\bm{Z}_{[g]}\bm{\Pi}+\bm{W}_{[g]}\bm{\delta})\Big\|_2^4\lesssim\|\widetilde{\bm{Z}}_{[h]}\bm{\Pi}\|_2^4+\|\bm{C}_{[h,h]}\|_2^4(\|\bm{Z}_{[h]}\bm{\Pi}\|_2^4+\|\bm{W}_{[h]}\bm{\delta}\|_2^4)=O(n_h^2).
\end{aligned}$$
In addition, by Rosenthal's inequality and Assumption \ref{Ass3}, we have
$$\begin{aligned}
    \operatorname{E}\Big\|\sum_{g\neq h}^G\bm{C}_{[g,h]}^\top\bm{v}_{[g]}\Big\|_2^4&\lesssim\Big\{\!\operatorname{E}\!\big\|\sum_{g\neq h}^G\bm{C}_{[g,h]}^\top\bm{v}_{[g]}\big\|_2^2\Big\}^2+\sum_{g\neq h}^G\operatorname{E}\|\bm{C}_{[g,h]}^\top\bm{v}_{[g]}\|_2^4\\
    &\lesssim\widetilde{n}^2\Big\{\sum_{g=1}^G\|\bm{C}_{[g,h]}\|_F^2\Big\}^2+\widetilde{n}^2\sum_{g=1}^G\|\bm{C}_{[g,h]}\|_F^4\\
    &\lesssim\widetilde{n}^2\operatorname{tr}^2\{(\bm{C}^\top\bm{C})_{[h,h]}\}.
\end{aligned}$$
Therefore, by Equation \eqref{eq:A.7}, we have
\begin{equation}\label{eq:rn}
    \begin{aligned}
        \operatorname{E}\|\bm{r}_h\|_2^4\lesssim n_h^2+\widetilde{n}^2\operatorname{tr}^2\{(\bm{C}^\top\bm{C})_{[h,h]}\}\lesssim\widetilde{n}^4\lambda_{\max}^2(\bm{C}^\top\bm{C})=O(\widetilde{n}^4).
    \end{aligned}
\end{equation}
Furthermore, we have $\operatorname{E}(E_{111})\lesssim \widetilde{n}^3\sum_{h=1}^G\ell_h=\widetilde{n}^3w$. Therefore, we have $E_{111}=O_p(\widetilde{n}^3w)$.\\
For the second part $E_{112}$, by Cauchy's inequality and Equation \eqref{eq:rn}, we have
$$\begin{aligned}
    \operatorname{E}(E_{112})\leq\sum_{h=1}^G\Big\{\!\operatorname{E}\|\bm{r}_h\|_2^4\Big\}^{1/2}\Big\{\!\operatorname{E}\|\widetilde{\bm{x}}_{[h]}\|_2^4\Big\}^{1/2}\lesssim\widetilde{n}^2\sum_{h=1}^G\Big\{\!\operatorname{E}\|\widetilde{\bm{x}}_{[h]}\|_2^4\Big\}^{1/2}.
\end{aligned}$$
By Assumption \ref{Ass3} and Lemma \ref{lemma3}, we have
$$\begin{aligned}
    \operatorname{E}\|\widetilde{\bm{x}}_{[h]}\|_2^4\lesssim\|\widetilde{\bm{Z}}_{[h]}\bm{\Pi}\|_2^4+\operatorname{E}\|\bm{v}_{[h]}\|_2^4+\operatorname{E}\|(\bm{P}_w\bm{v})_{[h]}\|_2^4\lesssim\widetilde{n}^2\operatorname{tr}^2\{(\bm{P}_w)_{[h,h]}\}+n_h^2.
\end{aligned}$$
Then we have $\operatorname{E}(E_{112})\lesssim\widetilde{n}^3\operatorname{tr}(\bm{P}_w)+n\widetilde{n}^2=O(\widetilde{n}^3w+n\widetilde{n}^2)$. Then $E_{112}=O_p(\widetilde{n}^3w+n\widetilde{n}^2)$. By Lemma \ref{lemma0}, we can obtain that
\begin{equation}\label{eq:A.15}
    \Delta=O_p(\widetilde{n}{n}^{-1/2}).
\end{equation}
Then by Assumption \ref{Ass2}, we can conclude that $E_{11}=O_p(\widetilde{n}^3w+\widetilde{n}^4)$.

In addition, for $E_{12}$, note that
$$\begin{aligned}
    \operatorname{E}(E_{12})\lesssim\underbrace{\operatorname{E}\Big[\sum_{h=1}^G\Big\{\sum_{g\neq h}^G(\bm{\Pi}^\top\bm{Z}_{[g]}^\top+\bm{\delta}^\top\bm{W}_{[g]}^\top)\bm{C}_{[g,h]}\bm{u}_{[h]}\Big\}^2\Big]}_{E_{121}}+\underbrace{\operatorname{E}\Big\{\sum_{h=1}^G\Big(\sum_{g\neq h}^G\bm{v}_{[g]}^\top\bm{C}_{[g,h]}\bm{u}_{[h]}\Big)^2\Big\}}_{E_{122}}.
\end{aligned}$$
For the first part $E_{121}$, by Assumptions \ref{Ass3} and \ref{Ass4} and Equation \eqref{eq:A.5}, we have
$$\begin{aligned}
    E_{121}&\lesssim\,\widetilde{n}\sum_{h=1}^G\Big\|\sum_{g\neq h}^G\bm{\Pi}^\top\bm{Z}_{[g]}^\top\bm{C}_{[g,h]}\Big\|_F^2+\widetilde{n}\sum_{h=1}^G\Big\|\sum_{g\neq h}^G\bm{\delta}^\top\bm{W}_{[g]}^\top\bm{C}_{[g,h]}\Big\|_F^2\\
    &\lesssim\,\widetilde{n}\sum_{h=1}^G\|\widetilde{\bm{Z}}_{[h]}\bm{\Pi}\|_F^2+\widetilde{n}\sum_{h=1}^G\|\widetilde{\bm{Z}}_{[h]}\bm{\Pi}\|_F^2\|\bm{C}_{[h,h]}\|_F^2+\widetilde{n}\sum_{h=1}^G\|\bm{W}_{[h]}\bm{\delta}\|_F^2\|\bm{C}_{[h,h]}\|_F^2\\
    &\lesssim \,\widetilde{n}n+\widetilde{n}^2\|\mathbb{D}(\bm{C})\|_F^2=O(\widetilde{n}n+\widetilde{n}^2w).
\end{aligned}$$
For the second part $E_{122}$, by Assumption \ref{Ass3} and Equation \eqref{eq:A.12}, we have
$$\begin{aligned}
    E_{122}=\sum_{h=1}^G\sum_{g\neq h}^G\operatorname{tr}(\bm{C}_{[g,h]}^\top\bm{V}_g\bm{C}_{[g,h]}\bm{U}_h)\lesssim\widetilde{n}^2\sum_{h=1}^G\sum_{g=1}^G\|\bm{C}_{[g,h]}\|_F^2=\widetilde{n}^2\operatorname{tr}(\bm{C}^\top\bm{C})=O(\widetilde{n}^2k).
\end{aligned}$$
Then we have $\operatorname{E}(E_{12})=O(\widetilde{n}^2n)$. By Markov's inequality, we have $E_{12}=O_p(\widetilde{n}^2n)$.

Furthermore, by Assumption \ref{Ass2} and $\widetilde{n}^5w=o(n)$, we have $$E_1=O_p(\widetilde{n}^3w+\widetilde{n}^4)+O_p\{\sqrt{n(\widetilde{n}^5w+\widetilde{n}^6)}\}=o_p(n).$$

For the second term $E_2$, by Cauchy's inequality, we have 
$$\begin{aligned}
    |E_2|&\leq\Bigg|2\sum_{g=1}^G\sum_{h\neq g}^G\bm{x}_{[g]}^\top\bm{C}_{[g,h]}\bm{d}_{[h]}\bm{x}_{[h]}^\top\bm{C}_{[h,g]}\bm{u}_{[g]}\Bigg|+\Bigg|\sum_{g=1}^G\sum_{h\neq g}^G\bm{x}_{[g]}^\top\bm{C}_{[g,h]}\bm{d}_{[h]}\bm{x}_{[h]}^\top\bm{C}_{[h,g]}\bm{d}_{[g]}\Bigg|\\
    &\lesssim\sqrt{\sum_{g=1}^G\sum_{h\neq g}^G(\bm{x}_{[g]}^\top\bm{C}_{[g,h]}\bm{d}_{[h]})^2}\cdot\sqrt{\sum_{g=1}^G\sum_{h\neq g}^G(\bm{x}_{[g]}^\top\bm{C}_{[g,h]}\bm{u}_{[h]})^2}+\sum_{g=1}^G\sum_{h\neq g}^G(\bm{x}_{[g]}^\top\bm{C}_{[g,h]}\bm{d}_{[h]})^2\\
    &=:\sqrt{E_{21}E_{22}}+E_{21}.
\end{aligned}$$

Furthermore, for $E_{21}$, note that
$$\begin{aligned}
    E_{21}\lesssim\underbrace{\sum_{g=1}^G\sum_{h\neq g}^G\Big\{\bm{x}_{[g]}^\top\bm{C}_{[g,h]}(\bm{P}_w\bm{u})_{[h]}\Big\}^2}_{E_{211}}+\Delta^2\underbrace{\sum_{g=1}^G\sum_{h\neq g}^G\Big\{\bm{x}_{[g]}^\top\bm{C}_{[g,h]}\widetilde{\bm{x}}_{[h]}\Big\}^2}_{E_{212}}.
\end{aligned}$$
For the first part $E_{211}$, by Cauchy's inequality and Equation \eqref{eq:A.7}, we have
$$\begin{aligned}
    \operatorname{E}(E_{211})&\leq\sum_{g=1}^G\sum_{h\neq g}^G\|\bm{C}_{[g,h]}\|_F^2\operatorname{E}\!\Big\{\|\bm{x}_{[g]}\|_2^2\|(\bm{P}_w\bm{u})_{[h]}\|_2^2\Big\}\\
    &\leq\sum_{g=1}^G\sum_{h\neq g}^G\|\bm{C}_{[g,h]}\|_F^2\sqrt{\operatorname{E}\|\bm{x}_{[g]}\|_2^4}\sqrt{\operatorname{E}\|(\bm{P}_w\bm{u})_{[h]}\|_2^4}\\
    &\lesssim\widetilde{n}^2\sum_{g=1}^G\sum_{h\neq g}^G\ell_h\|\bm{C}_{[g,h]}\|_F^2\lesssim\widetilde{n}^3\sum_{h=1}^G\ell_h\lambda_{\max}(\bm{C}^\top\bm{C})=O(\widetilde{n}^3w).
\end{aligned}$$
Here the third inequality holds because by Assumptions \ref{Ass3} and \ref{Ass4}, $\operatorname{E}\|\bm{x}_{[g]}\|_2^4\lesssim\|\bm{Z}_{[g]}\bm{\Pi}\|_2^4+\|\bm{W}_{[g]}\bm{\delta}\|_2^4+\operatorname{E}\|\bm{v}_{[g]}\|_2^4=O(n_g^2)$ and by Lemma \ref{lemma3}, we have $\operatorname{E}\|(\bm{P}_w\bm{u})_{[h]}\|_2^4=O(\widetilde{n}^2\ell_h^2)$. Then by Markov's inequality, we have $E_{211}=O_p(\widetilde{n}^3w)$. \\
For the second part $E_{212}$, by Cauchy's inequality, Assumptions \ref{Ass3}, \ref{Ass4} and Equation \eqref{eq:A.7}, we have
$$\begin{aligned}
    \operatorname{E}(E_{212})&\leq\sum_{g=1}^G\sum_{h\neq g}^G\|\bm{C}_{[g,h]}\|_F^2\operatorname{E}\!\Big\{\|\bm{x}_{[g]}\|_2^2\|\widetilde{\bm{Z}}_{[h]}\bm{\Pi}+\widetilde{\bm{v}}_{[h]}\|_2^2\Big\}\\
    &\leq\sum_{g=1}^G\sum_{h\neq g}^G\|\bm{C}_{[g,h]}\|_F^2\sqrt{\operatorname{E}\|\bm{x}_{[g]}\|_2^4}\sqrt{\|\widetilde{\bm{Z}}_{[h]}\bm{\Pi}\|_2^4+\operatorname{E}\|\bm{v}_{[h]}\|_2^4+\operatorname{E}\|(\bm{P}_w\bm{v})_{[h]}\|_2^4}\\
    &\lesssim\widetilde{n}\sum_{g=1}^G\sum_{h\neq g}^G(\widetilde{n}\ell_h+n_h)\|\bm{C}_{[g,h]}\|_F^2\lesssim\widetilde{n}^2\sum_{h=1}^G(\widetilde{n}\ell_h+n_h)\lambda_{\max}(\bm{C}^\top\bm{C})=O(\widetilde{n}^3w+\widetilde{n}^2n).
\end{aligned}$$
Then by Markov's inequality, we have $E_{212}=O_p(\widetilde{n}^3w+\widetilde{n}^2n)$. Then combined with \eqref{eq:A.15}, we can conclude that $E_{21}=O_p(\widetilde{n}^3w+\widetilde{n}^4)$.

In addition, for $E_{22}$, by Assumptions \ref{Ass3}, \ref{Ass4} and Equation \eqref{eq:A.12}, we have
$$\begin{aligned}
    \operatorname{E}(E_{22})&\leq\sum_{g=1}^G\sum_{h\neq g}^G\operatorname{E}(\|\bm{x}_{[g]}\|_F^2)\|\bm{C}_{[g,h]}\|_F^2\operatorname{E}(\|\bm{u}_{[h]}\|_F^2)\\
    &=\sum_{g=1}^G\sum_{h\neq g}^G\Big\{\|\bm{Z}_{[g]}\bm{\Pi}\|_F^2+\|\bm{W}_{[g]}\bm{\delta}\|_F^2+\sum_{i\in[g]}\operatorname{E}(v_i^2)\Big\}\Big\{\sum_{i\in[h]}\operatorname{E}(u_i^2)\Big\}\|\bm{C}_{[g,h]}\|_F^2\\
    &\lesssim\,\widetilde{n}^2\sum_{g=1}^G\sum_{h=1}^G\|\bm{C}_{[g,h]}\|_F^2=\widetilde{n}^2\operatorname{tr}(\bm{C}^\top\bm{C})=O(\widetilde{n}^2k).
\end{aligned}$$
Then we can obtain that $E_{22}=O_p(\widetilde{n}^2k)$.

Furthermore, by Assumption \ref{Ass2} and $\widetilde{n}^5w=o(n)$, we have
$$E_2=O_p(\widetilde{n}^3w+\widetilde{n}^4)+O_p\{\sqrt{k(\widetilde{n}^5w+\widetilde{n}^6)}\}=o_p(n).$$
Then we can conclude that $\widehat{\Sigma}-\widetilde{\Sigma}=o_p(n)$.

\textbf{We next consider to prove $\widetilde{\Sigma}-\Sigma_n^\circ=o_p(n)$.} For notational simplicity, denote $\bm{\mu}_{[g]}=\bm{Z}_{[g]}\bm{\Pi}+\bm{W}_{[g]}\bm{\delta}$ and $\bar{\bm C}=\bm C^\top$. Then we have $\bm{x}_{[g]}=\bm{\mu}_{[g]}+\bm{v}_{[g]}$. In addition, we denote $\bm{a}_h=\sum_{g\neq h}^G\bm{C}_{[g,h]}^\top\bm{\mu}_{[g]}$ and $\bm{a}=(\bm{a}_1^\top,\cdots,\bm{a}_G^\top)^\top$. Furthermore, we have
$$\begin{aligned}
    \widetilde{\Sigma}-\Sigma_n^\circ=&\underbrace{\sum_{h=1}^G\bm{a}_h^\top\{\bm{u}_{[h]}\bm{u}_{[h]}^\top-\bm{U}_h\}\bm{a}_h}_{I_1}+\underbrace{2\sum_{h=1}^G\sum_{g\neq h}^G\bm{a}_h^\top\bm{u}_{[h]}\bm{u}_{[h]}^\top\bm{C}_{[g,h]}^\top\bm{v}_{[g]}}_{I_2}\\
    &+\underbrace{\sum_{h=1}^G\sum_{g\neq l\neq h}^G\bm{v}_{[g]}^\top\bm{C}_{[g,h]}\bm{u}_{[h]}\bm{u}_{[h]}^\top\bm{C}_{[l,h]}^\top\bm{v}_{[l]}}_{I_3}\\
    &+\underbrace{\sum_{h=1}^G\sum_{g\neq h}^G\Big\{ \bm{v}_{[g]}^\top\bm{C}_{[g,h]}\bm{u}_{[h]}\bm{u}_{[h]}^\top\bm{C}_{[g,h]}^\top\bm{v}_{[g]}-\operatorname{tr}(\bm{C}_{[g,h]}\bm{U}_h\bm{C}_{[g,h]}^\top\bm{V}_g)\Big\}}_{I_4}\\
    &+\underbrace{\sum_{g=1}^G\sum_{h\neq g}^G\bm{\mu}_{[g]}^\top\bm{C}_{[g,h]}\bm{u}_{[h]}\bm{\mu}_{[h]}^\top\bm{C}_{[h,g]}\bm{u}_{[g]}}_{I_5}+\underbrace{2\sum_{g=1}^G\sum_{h\neq g}^G\bm{\mu}_{[g]}^\top\bm{C}_{[g,h]}\bm{u}_{[h]}\bm{v}_{[h]}^\top\bm{C}_{[h,g]}\bm{u}_{[g]}}_{I_6}\\
    &+\underbrace{\sum_{g=1}^G\sum_{h\neq g}^G\Big\{\bm{v}_{[g]}^\top\bm{C}_{[g,h]}\bm{u}_{[h]}\bm{v}_{[h]}^\top\bm{C}_{[h,g]}\bm{u}_{[g]}-\operatorname{tr}(\bm{C}_{[g,h]}\bm{\Omega}_h\bm{C}_{[h,g]}\bm{\Omega}_g)\Big\}}_{I_7}.
\end{aligned}$$
We first make an analysis of $\bm{a}_h$. Note that
$$\begin{aligned}
    \bm{a}_h=\sum_{g=1}^G\bar{\bm{C}}_{[h,g]}\bm{\mu}_{[g]}-\bm{C}_{[h,h]}^\top\bm{\mu}_{[h]}=(\bar{\bm{C}}\bm{\mu})_{[h]}-\bm{C}_{[h,h]}^\top\bm{\mu}_{[h]}.
\end{aligned}$$
Note that 
$$\begin{aligned}
    \bar{\bm{C}}\bm{\mu}&=\bm{Q}_w\bm{D}\{\bm{P}-\mathbb{D}(\bm{P})\}\bm{Q}_w(\bm{Z}\bm{\Pi}+\bm{W}\bm{\delta})\\
    &=\bm{Q}_w\bm{D}\{\bm{P}-\mathbb{D}(\bm{P})\}\widetilde{\bm{Z}}\bm{\Pi}\\
    &=\bm{Q}_w\bm{D}\{\bm{I}-\mathbb{D}(\bm{P})\}\widetilde{\bm{Z}}\bm{\Pi}\\
    &=\widetilde{\bm{Z}}\bm{\Pi}.
\end{aligned}$$
Then we have 
\begin{equation}\label{eq:A.16}
    \bm{a}_h=\widetilde{\bm{Z}}_{[h]}\bm{\Pi}-\bm{C}_{[h,h]}^\top\bm{\mu}_{[h]}.
\end{equation}

For the first term $I_1$, we have
$$\begin{aligned}
    \operatorname{E}(I_1^2)&=\sum_{h=1}^G\operatorname{E}\Big\{\bm{a}_h^\top(\bm{u}_{[h]}\bm{u}_{[h]}^\top-\bm{U}_h)\bm{a}_h\bm{a}_h^\top(\bm{u}_{[h]}\bm{u}_{[h]}^\top-\bm{U}_h)\bm{a}_h\Big\}\\
    &\leq\sum_{h=1}^G\|\bm{a}_h\|_F^4\operatorname{E}\Big\{\|\bm{u}_{[h]}\bm{u}_{[h]}^\top-\bm{U}_h\|_F^2\Big\}\lesssim\,\widetilde{n}^2\sum_{h=1}^G\|\bm{a}_h\|_F^4,
\end{aligned}$$
where the last inequality holds because by Assumption \ref{Ass3}, we have
\begin{equation}\label{eq:A.17}
    \operatorname{E}\Big\{\|\bm{u}_{[h]}\bm{u}_{[h]}^\top-\bm{U}_h\|_F^2\Big\}\lesssim\operatorname{E}\big(\|\bm{u}_{[h]}\|_2^4\big)=\sum_{i\in[h]}\sum_{j\in[h]}\operatorname{E}(u_i^2u_j^2)=O(n_h^2).
\end{equation}
Furthermore, combined with Equations \eqref{eq:A.5}, \eqref{eq:A.8}, \eqref{eq:A.16} and Assumption \ref{Ass4}, we have
$$\begin{aligned}
    \sum_{h=1}^G\|\bm{a}_h\|_F^4&\lesssim\sum_{h=1}^G\|\widetilde{\bm{Z}}_{[h]}\bm{\Pi}\|_F^4+\sum_{h=1}^G\|\bm{C}_{[h,h]}\|_F^4\|\bm{Z}_{[h]}\bm{\Pi}\|_F^4+\sum_{h=1}^G\|\bm{C}_{[h,h]}\|_F^4\|\bm{W}_{[h]}\bm{\delta}\|_F^4\\
    &\lesssim\,\widetilde{n}n+\widetilde{n}^2\sum_{h=1}^G\|\bm{C}_{[h,h]}\|_F^4\\
    &\lesssim\,\widetilde{n}n+\widetilde{n}^3\|\mathbb{D}(\bm{C})\|_F^2=O(\widetilde{n}n).
\end{aligned}$$
As a result, by Assumption \ref{Ass2}, we have $\operatorname{E}(I_1^2)=O(\widetilde{n}^3n)=o(n^2)$. Then by Markov's inequality, we can conclude that $I_1=o_p(n)$.

For the second term $I_2$, we have
$$\begin{aligned}
    \operatorname{E}(I_2^2)=&\sum_{g=1}^G\sum_{h_1\neq g}^G\sum_{h_2\neq g}^G\operatorname{E}\Big\{\bm{a}_{h_1}^\top\bm{u}_{[h_1]}\bm{u}_{[h_1]}^\top\bm{C}_{[g,h_1]}^\top\bm{V}_g\bm{C}_{[g,h_2]}\bm{u}_{[h_2]}\bm{u}_{[h_2]}^\top\bm{a}_{h_2}\Big\}\\
    \lesssim&\,\widetilde{n}\underbrace{\sum_{g=1}^G\sum_{h\neq g}^G\operatorname{E}\Big\{\bm{a}_{h}^\top\bm{u}_{[h]}\bm{u}_{[h]}^\top\bm{C}_{[g,h]}^\top\bm{C}_{[g,h]}\bm{u}_{[h]}\bm{u}_{[h]}^\top\bm{a}_{h}\Big\}}_{I_{21}}+\widetilde{n}\underbrace{\sum_{g=1}^G\sum_{h_1\neq g}^G\sum_{h_2\neq g}^G\bm{a}_{h_1}^\top\bm{U}_{h_1}\bm{C}_{[g,h_1]}^\top\bm{C}_{[g,h_2]}\bm{U}_{h_2}\bm{a}_{h_2}}_{I_{22}}.
\end{aligned}$$
For the part $I_{21}$, by Assumption \ref{Ass3}, we have
$$\begin{aligned}
    I_{21}&\leq\sum_{g=1}^G\sum_{h\neq g}^G\|\bm{a}_h\|_F^2\|\bm{C}_{[g,h]}\|_F^2\operatorname{E}\!\big(\|\bm{u}_{[h]}\|_F^4\big)\\
    &\leq\sum_{g=1}^G\sum_{h=1}^G\|\bm{a}_h\|_F^2\|\bm{C}_{[g,h]}\|_F^2\Big\{\sum_{i\in[h]}\sum_{j\in[h]}\operatorname{E}(u_i^2u_j^2)\Big\}\\
    &\lesssim \,\widetilde{n}^2\sum_{g=1}^G\sum_{h=1}^G\|\bm{a}_h\|_F^2\|\bm{C}_{[g,h]}\|_F^2.
\end{aligned}$$
Furthermore, by Equations \eqref{eq:A.8}, \eqref{eq:A.16} and Assumption \ref{Ass4}, we have
\begin{equation}\label{eq:A.18}
    \|\bm{a}_h\|_F^2\lesssim\|\widetilde{\bm{Z}}_{[h]}\bm{\Pi}\|_F^2+\|\bm{C}_{[h,h]}\|_F^2\big(\|\bm{Z}_{[h]}\bm{\Pi}\|_F^2+\|\bm{W}_{[h]}\bm{\delta}\|_F^2\big)=O(\widetilde{n}^2).
\end{equation}
Then by Equation \eqref{eq:A.12}, we can conclude that $I_{21}\lesssim\,\widetilde{n}^4\sum_{g=1}^G\sum_{h=1}^G\|\bm{C}_{[g,h]}\|_F^2=\,\widetilde{n}^4\operatorname{tr}(\bm{C}^\top\bm{C})=O(\widetilde{n}^4k).$\\
For the part $I_{22}$, we have
$$\begin{aligned}
    I_{22}=\sum_{g=1}^G\Big\|\sum_{h\neq g}^G\bm{C}_{[g,h]}\bm{U}_h\bm{a}_h\Big\|_F^2\lesssim\underbrace{\sum_{g=1}^G\Big\|\sum_{h< g}\bm{C}_{[g,h]}\bm{U}_h\bm{a}_h\Big\|_F^2}_{I_{221}}+\underbrace{\sum_{g=1}^G\Big\|\sum_{h> g}^G\bm{C}_{[g,h]}\bm{U}_h\bm{a}_h\Big\|_F^2}_{I_{222}}.
\end{aligned}$$
Note that by Assumption \ref{Ass3}, we have
$$\begin{aligned}
    I_{221}=\sum_{g=1}^G\Big\|\sum_{h=1}^G\bm{L}_{[g,h]}\bm{U}_h\bm{a}_h\Big\|_F^2&=\bm{a}^\top\bm{U}\Big\{\sum_{g=1}^G\bm{L}_{[g]}^\top\bm{L}_{[g]}\Big\}\bm{U}\bm{a}\\&\leq\|\bm{a}\|_F^2\|\bm{U}\|_2^2\|\bm{L}^\top\bm{L}\|_F^2\lesssim\widetilde{n}^2\|\bm{a}\|_F^2\|\bm{L}^\top\bm{L}\|_F^2.
\end{aligned}$$
By Equations \eqref{eq:A.5}, \eqref{eq:A.18} and Assumption \ref{Ass4}, we have
$$\begin{aligned}
    \|\bm{a}\|_F^2=\sum_{h=1}^G\|\bm{a}_{[h]}\|_F^2&\lesssim\sum_{h=1}^G\|\widetilde{\bm{Z}}_{[h]}\bm{\Pi}\|_F^2+\sum_{h=1}^G\|\bm{C}_{[h,h]}\|_F^2\big(\|\bm{Z}_{[h]}\bm{\Pi}\|_F^2+\|\bm{W}_{[h]}\bm{\delta}\|_F^2\big)\\
    &\lesssim n+\widetilde{n}\|\mathbb{D}(\bm{C})\|_F^2=O(n+\widetilde{n}w).
\end{aligned}$$
Then combined with Equation \eqref{eq:A.13}, we have $I_{221}\lesssim\widetilde{n}^2(n+\widetilde{n}w)\sqrt{k}=O(\widetilde{n}^2n\sqrt{n}).$ Similarly, we can prove that $I_{222}=O(\widetilde{n}^2n\sqrt{n}).$ Then $I_{22}=O(\widetilde{n}^2n\sqrt{n})$. Furthermore, by Assumption \ref{Ass2}, we have 
$$E(I_2^2)\lesssim\widetilde{n}^5k+\widetilde{n}^3n\sqrt{n}=o(n^2).$$
Then by Markov's inequality, we can conclude that $I_2=o_p(n)$.

For the third term $I_3$, we have
$$\begin{aligned}
    I_3=\underbrace{\sum_{h=1}^G\sum_{g\neq l\neq h}^G\bm{v}_{[g]}^\top\bm{C}_{[g,h]}(\bm{u}_{[h]}\bm{u}_{[h]}^\top-\bm{U}_h)\bm{C}_{[l,h]}^\top\bm{v}_{[l]}}_{I_{31}}+\underbrace{\sum_{h=1}^G\sum_{g\neq l\neq h}^G\bm{v}_{[g]}^\top\bm{C}_{[g,h]}\bm{U}_h\bm{C}_{[l,h]}^\top\bm{v}_{[l]}}_{I_{32}}.
\end{aligned}$$
For the part $I_{31}$, note that
$$\begin{aligned}
    \operatorname{E}(I_{31}^2)\lesssim&\sum_{h=1}^G\sum_{g\neq l\neq h}^G\operatorname{E}\Big\{\|\bm{v}_{[g]}\|_2^2\|\bm{v}_{[l]}\|_2^2\|\bm{C}_{[g,h]}\|_F^2\|\bm{C}_{[l,h]}\|_F^2\|\bm{u}_{[h]}\bm{u}_{[h]}^\top-\bm{U}_h\|_F^2\Big\}\\
    &+\sum_{h=1}^G\sum_{g\neq l\neq h}^G\operatorname{E}\Big\{\|\bm{v}_{[l]}\|_2^2\|\bm{u}_{[h]}\bm{u}_{[h]}^\top-\bm{U}_h\|_F\|\bm{u}_{[g]}\bm{u}_{[g]}^\top-\bm{U}_g\|_F\|\bm{v}_{[h]}\|_2\|\bm{v}_{[g]}\|_2\\
    &\quad\quad\quad\quad\quad\quad\quad\quad\|\bm{C}_{[l,h]}\|_F\|\bm{C}_{[g,h]}\|_F\|\bm{C}_{[h,g]}\|_F\|\bm{C}_{[l,g]}\|_F\Big\}.
\end{aligned}$$
By Cauchy's inequality, Equation \eqref{eq:A.17} and Assumption \ref{Ass3}, we have
$$\operatorname{E}\Big\{\|\bm{u}_{[h]}\bm{u}_{[h]}^\top-\bm{U}_h\|_F\|\bm{v}_{[h]}\|_2\Big\}\leq\sqrt{\operatorname{E}\Big\{\|\bm{u}_{[h]}\bm{u}_{[h]}^\top-\bm{U}_h\|_F^2\Big\}}\cdot\sqrt{\operatorname{E}(\|\bm{v}_{[h]}\|_2^2)}=O(\sqrt{n_h^3}).$$
Then by Equation \eqref{eq:A.17} and Assumption \ref{Ass3}, we have
$$\begin{aligned}
    \operatorname{E}(I_{31}^2)&\lesssim\,\widetilde{n}^4\sum_{h,g,l=1}^G\|\bm{C}_{[g,h]}\|_F^2\|\bm{C}_{[l,h]}\|_F^2+\widetilde{n}^4\sum_{h,g,l=1}^G\|\bm{C}_{[l,h]}\|_F\|\bm{C}_{[g,h]}\|_F\|\bm{C}_{[h,g]}\|_F\|\bm{C}_{[l,g]}\|_F\\
    &\leq\,\widetilde{n}^4\sum_{h,g,l=1}^G\|\bm{C}_{[g,h]}\|_F^2\|\bm{C}_{[l,h]}\|_F^2+\widetilde{n}^4\sqrt{\sum_{h,g,l=1}^G\|\bm{C}_{[l,h]}\|_F^2\|\bm{C}_{[g,h]}\|_F^2}\cdot\sqrt{\sum_{h,g,l=1}^G\|\bm{C}_{[l,h]}\|_F^2\|\bm{C}_{[g,h]}\|_F^2}\\
    &\lesssim\,\widetilde{n}^4\sum_{h=1}^G\sum_{g=1}^G\sum_{l=1}^G\|\bm{C}_{[g,h]}\|_F^2\|\bm{C}_{[l,h]}\|_F^2\\
    &=\,\widetilde{n}^4\sum_{h=1}^G\operatorname{tr}^2\{(\bm{C}^\top\bm{C})_{[h,h]}\}\lesssim\widetilde{n}^5\lambda_{\max}(\bm{C}^\top\bm{C})\operatorname{tr}(\bm{C}^\top\bm{C})=O(\widetilde{n}^5k),
\end{aligned}$$
where the last inequality follows from Equations \eqref{eq:A.7} and \eqref{eq:A.12}. Then by Markov's inequality and Assumption \ref{Ass2}, we have $I_{31}=O_p(\sqrt{\widetilde{n}^5k})=o_p(n)$.\\
For the part $I_{32}$, by Assumptions \ref{Ass3}, note that
$$\begin{aligned}
    \operatorname{E}(I_{32}^2)&\lesssim\sum_{h_1=1}^G\sum_{h_2=1}^G\sum_{g\neq l\neq h_1,h_2}^G\operatorname{tr}\Big(\bm{C}_{[g,h_1]}\bm{U}_{h_1}\bm{C}_{[l,h]}^\top\bm{V}_l\bm{C}_{[l,h_2]}\bm{U}_{h_2}\bm{C}_{[g,h_2]}^\top\bm{V}_{g}\Big)\\
    &=\sum_{g=1}^G\sum_{l\neq g}^G\operatorname{tr}\Big\{\Big(\sum_{h\neq g,l}^G\bm{C}_{[g,h]}\bm{U}_{h}\bm{C}_{[l,h]}^\top\Big)\bm{V}_l\Big(\sum_{h\neq g,l}^G\bm{C}_{[g,h]}\bm{U}_{h}\bm{C}_{[l,h]}^\top\Big)^\top\bm{V}_g\Big\}\\
    &\lesssim\,\widetilde{n}^2\sum_{g=1}^G\sum_{l\neq g}^G\Big\|\sum_{h\neq g,l}^G\bm{C}_{[g,h]}\bm{U}_{h}\bm{C}_{[l,h]}^\top\Big\|_F^2\\
    &\lesssim\,\widetilde{n}^2\underbrace{\sum_{g=1}^G\sum_{l\neq g}^G\|\bm{C}_{[g]}\bm{U}\bm{C}_{[l]}^\top\|_F^2}_{I_{321}}+\lesssim\,\widetilde{n}^2\underbrace{\sum_{g=1}^G\sum_{l\neq g}^G\|\bm{C}_{[g,g]}\bm{U}_g\bm{C}_{[l,g]}^\top\|_F^2}_{I_{322}}.
\end{aligned}$$
By Assumption \ref{Ass3}, Equations \eqref{eq:A.7} and \eqref{eq:A.12}, we have
$$\begin{aligned}
    I_{321}&\leq\sum_{g=1}^G\sum_{l=1}^G\operatorname{tr}(\bm{C}_{[g]}\bm{U}\bm{C}_{[l]}^\top\bm{C}_{[l]}\bm{U}\bm{C}_{[g]})\\
    &=\sum_{g=1}^G\operatorname{tr}(\bm{C}_{[g]}\bm{U}\bm{C}^\top\bm{C}\bm{U}\bm{C}_{[g]})\lesssim\widetilde{n}^2\sum_{g=1}^G\operatorname{tr}(\bm{C}_{[g]}^\top\bm{C}_{[g]})\lesssim\widetilde{n}^2\operatorname{tr}(\bm{C}^\top\bm{C})=O(\widetilde{n}^2k).
\end{aligned}$$
In addition, by Assumption \ref{Ass3}, Equations \eqref{eq:A.8} and \eqref{eq:A.12}, we have
$$\begin{aligned}
    I_{322}&\leq\sum_{g=1}^G\sum_{l=1}^G\|\bm{C}_{[g,g]}\|_F^2\|\bm{U}_g\|_2^2\|\bm{C}_{[l,g]}\|_F^2\\
    &\lesssim\widetilde{n}^3\sum_{g=1}^G\sum_{l=1}^G\|\bm{C}_{[l,g]}\|_F^2=\widetilde{n}^3\operatorname{tr}(\bm{C}^\top\bm{C})=O(\widetilde{n}^3k).
\end{aligned}$$
Then by Assumption \ref{Ass2}, we can conclude that $\operatorname{E}(I_{32}^2)=O(\widetilde{n}^5k)=o(n^2)$. Furthermore, by Markov's inequality, we have $I_{32}=o_p(n)$. Then we can conclude that $I_3=o_p(n)$.

For the fourth term $I_4$, we have
$$\begin{aligned}
    I_4=\underbrace{\sum_{h=1}^G\sum_{g\neq h}^G\operatorname{tr}\Big\{\bm{C}_{[g,h]}(\bm{u}_{[h]}\bm{u}_{[h]}^\top-\bm{U}_h)\bm{C}_{[g,h]}^\top\bm{v}_{[g]}\bm{v}_{[g]}^\top\Big\}}_{I_{41}}+\underbrace{\sum_{h=1}^G\sum_{g\neq h}^G\operatorname{tr}\Big\{\bm{C}_{[g,h]}\bm{U}_h\bm{C}_{[g,h]}^\top(\bm{v}_{[g]}\bm{v}_{[g]}^\top-\bm{V}_g)\Big\}}_{I_{42}}.
\end{aligned}$$
For the part $I_{41}$, by Assumption \ref{Ass3} and Equations \eqref{eq:A.12}, \eqref{eq:A.17}, we have
$$\begin{aligned}
    \operatorname{E}(I_{41}^2)&\leq\sum_{h=1}^G\sum_{g_1\neq h}^G\sum_{g_2\neq h}^G\operatorname{E}\Big\{\|\bm{u}_{[h]}\bm{u}_{[h]}^\top-\bm{U}_h\|_F^2\|\bm{v}_{[g_1]}\|_2^2\|\bm{v}_{[g_2]}\|_2^2\|\bm{C}_{[g_1,h]}\|_F^2\|\bm{C}_{[g_2,h]}\|_F^2\Big\}\\
    &\lesssim\,\widetilde{n}^4\sum_{h=1}^G\Big(\sum_{g=1}^G\|\bm{C}_{[g,h]}\|_F^2\Big)^2=\widetilde{n}^4\sum_{h=1}^G\operatorname{tr}^2\{(\bm{C}^\top\bm{C})_{[h,h]}\}\lesssim\widetilde{n}^5\operatorname{tr}(\bm{C}^\top\bm{C})=O(\widetilde{n}^5k).
\end{aligned}$$
Then by Markov's inequality and Assumption \ref{Ass2}, we have $I_{41}=O_p(\sqrt{\widetilde{n}^5k})=o_p(n)$.\\
For the part $I_{42}$, by Assumption \ref{Ass3} and Equations \eqref{eq:A.12}, \eqref{eq:A.17}, we have
\begin{equation}\label{eq:A.19}
    \begin{aligned}
    \operatorname{E}(I_{42}^2)&\leq\sum_{g=1}^G\sum_{h_1\neq g}^G\sum_{h_2\neq g}^G\operatorname{E}\Big\{\|\bm{v}_{[g]}\bm{v}_{[g]}^\top-\bm{V}_g\|_F^2\|\bm{U}_{h_1}\|_2\|\bm{U}_{h_2}\|_2\|\bm{C}_{[g,h_1]}\|_F^2\|\bm{C}_{[g,h_2]}\|_F^2\Big\}\\
    &\lesssim\,\widetilde{n}^4\sum_{g=1}^G\Big(\sum_{h=1}^G\|\bm{C}_{[g,h]}\|_F^2\Big)^2=\widetilde{n}^4\sum_{g=1}^G\operatorname{tr}^2\{(\bm{C}\bm{C}^\top)_{[g,g]}\}\lesssim\widetilde{n}^5\operatorname{tr}(\bm{C}^\top\bm{C})=O(\widetilde{n}^5k).
\end{aligned}
\end{equation}
Then by Markov's inequality and Assumption \ref{Ass2}, we have $I_{42}=O_p(\sqrt{\widetilde{n}^5k})=o_p(n)$. Furthermore, we can conclude that $I_4=o_p(n)$.

For the fifth term $I_5$, we have
$$\begin{aligned}
    \operatorname{E}(I_5^2)&\leq\sum_{g=1}^G\sum_{h\neq g}^G\operatorname{E}\Big\{\|\bm{\mu}_{[g]}\|_F^2\|\bm{\mu}_{[h]}\|_F^2\|\bm{C}_{[g,h]}\|_F^2\|\bm{C}_{[h,g]}\|_F^2\|\bm{u}_{[h]}\|_2^2\|\bm{u}_{[g]}\|_2^2\Big\}\\
    &\lesssim\,\widetilde{n}^4\sum_{g=1}^G\sum_{h=1}^G\|\bm{C}_{[g,h]}\|_F^2\|\bm{C}_{[h,g]}\|_F^2\\
    &\lesssim\widetilde{n}^4\sum_{g=1}^G\Big(\sum_{h=1}^G\|\bm{C}_{[g,h]}\|_F^2\Big)^2=O(\widetilde{n}^5k),
\end{aligned}$$
where the second inequality follows because by Assumptions \ref{Ass3} and \ref{Ass4}, $\|\bm{\mu}_{[g]}\|_F^2\lesssim\|\bm{Z}_{[g]}\bm{\Pi}\|_F^2+\|\bm{W}_{[g]}\bm{\delta}\|_F^2=O(n_g)$ and $\operatorname{E}(\|\bm{u}_{[h]}\|_2^2)=O(n_h^2)$ and the last equality follows from Equation \eqref{eq:A.19}. Then, by Assumption 2 and Markov's inequality, we have \(I_5=o_p(n)\).

For the sixth term $I_6$, we have
$$\begin{aligned}
    \operatorname{E}(I_6^2)\lesssim&\underbrace{\sum_{g=1}^G\sum_{h_1\neq g}^G\sum_{h_2\neq g}^G\bm{\mu}_{[g]}^\top\bm{C}_{[g,h_1]}\bm{\Omega}_{h_1}\bm{C}_{[h_1,g]}\bm{U}_g\bm{C}_{[h_2,g]}^\top\bm{\Omega}_{h_2}\bm{C}_{[g,h_2]}^\top\bm{\mu}_{[g]}}_{I_{61}}\\
    &+\underbrace{\sum_{g=1}^G\sum_{h\neq g}^G\operatorname{E}\Big\{\|\bm{\mu}_{[g]}\|_F^2\|\bm{C}_{[g,h]}\|_F^2\|\bm{C}_{[h,g]}\|_F^2\|\bm{u}_{[h]}\|_2^2\|\bm{v}_{[h]}\|_2^2\|\bm{u}_{[g]}\|_F^2\Big\}}_{I_{62}}.
\end{aligned}$$
For the part $I_{61}$, by Assumption \ref{Ass3}, we have
$$\begin{aligned}
    I_{61}&\lesssim\,\widetilde{n}\sum_{g=1}^G\Big\|\sum_{h\neq g}^G\bm{\mu}_{[g]}^\top\bm{C}_{[g,h]}\bm{\Omega}_{h}\bm{C}_{[h,g]}\Big\|_F^2\\
    &\lesssim\,\widetilde{n}\sum_{g=1}^G\|\bm{\mu}_{[g]}^\top\bm{C}_{[g]}\bm{\Omega}\bar{\bm{C}}_{[g]}^\top\|_F^2+\widetilde{n}\sum_{g=1}^G\|\bm{\mu}_{[g]}\|_F^2\|\bm{C}_{[g,g]}\|_F^4\|\bm{\Omega}_g\|_2^2\\
    &\lesssim\,\widetilde{n}\sum_{g=1}^G\|\bm{\mu}_{[g]}\|_F^2\|\bm{C}_{[g]}\|_F^2\|\bm{\Omega}\|_2^2\|\bar{\bm{C}}_{[g]}\|_F^2+\widetilde{n}\sum_{g=1}^G\|\bm{\mu}_{[g]}\|_F^2\|\bm{C}_{[g,g]}\|_F^4\|\bm{\Omega}_g\|_2^2\\
    &\lesssim\widetilde{n}^3\sum_{g=1}^G\|\bm{\mu}_{[g]}\|_F^2\|\bm{C}_{[g]}\|_F^2\|\bar{\bm{C}}_{[g]}\|_F^2+\widetilde{n}^3\sum_{g=1}^G\|\bm{\mu}_{[g]}\|_F^2\|\bm{C}_{[g,g]}\|_F^4.
\end{aligned}$$
Note that $\|\bm{C}_{[g]}\|_F^2=\operatorname{tr}\{(\bm{C}^\top\bm{C})_{[g,g]}\}=O(\widetilde{n})$ and similarly, $\|\bar{\bm{C}}_{[g]}\|_F^2=O(\widetilde{n})$. Then combined with Equation \eqref{eq:A.8} and Assumptions \ref{Ass2}, \ref{Ass4}, we can obtain that
$$\begin{aligned}
    I_{61}\lesssim\,\widetilde{n}^5\sum_{g=1}^G\|\bm{Z}_{[g]}\bm{\Pi}\|_F^2+\widetilde{n}^5\sum_{g=1}^G\|\bm{W}_{[g]}\bm{\delta}\|_F^2=O(\widetilde{n}^5n)=o(n^2).
\end{aligned}$$
For the part $I_{62}$, similar to the proof of $\operatorname{E}(I_5^2)=O(\widetilde{n}^5k)$, we have
$$\begin{aligned}
    I_{62}\lesssim\,\widetilde{n}^4\sum_{g=1}^G\sum_{h=1}^G\|\bm{C}_{[g,h]}\|_F^2\|\bm{C}_{[h,g]}\|_F^2\lesssim\,\widetilde{n}^4\sum_{g=1}^G\Big(\sum_{h=1}^G\|\bm{C}_{[g,h]}\|_F^2\Big)^2=O(\widetilde{n}^5k)=o(n^2).
\end{aligned}$$
Then we can obtain that $\operatorname{E}(I_6^2)=o(n^2)$. By Markov's inequality, we have $I_6=o_p(n)$.

For the seventh term $I_7$, similar to the term $I_4$, we can prove that $I_7=o_p(n)$. In conclusion, we have $\widetilde{\Sigma}-\Sigma_n^\circ=o_p(n)$, which completes the proof.
\end{proof}

\setcounter{equation}{0}
\section{Lemmas}\label{D}
\begin{Lemma}\label{lemma0}
    Under the conditions of Theorem~\ref{theo2}, we have $$\bm{x}^\top\bm{C}\bm{x}=\Gamma_n\{1+o_p(1)\}=n\tau+o_p(n)~~\text{and}~~\widehat{\beta}^{\mathrm{CJIVE}}-\beta=O_p(\widetilde{n}n^{-1/2}).$$ 
\end{Lemma}
\begin{proof}
First, we consider the term $\bm{x}^\top\bm{C}\bm{x}$. Note that
$$\begin{aligned}
    \bm{x}^\top\bm{C}\bm{x}=\underbrace{\bm{\Pi}^\top\bm{Z}^\top\bm{C}\bm{Z}\bm{\Pi}}_{A_1}+\underbrace{\bm{v}^\top\bm{C}\bm{Z}\bm{\Pi}}_{A_2}+\underbrace{\bm{\Pi}^\top\bm{Z}^\top\bm{C}\bm{v}}_{A_3}+\underbrace{\bm{v}^\top\bm{C}\bm{v}}_{A_4}.
\end{aligned}$$
Recall that $\bm{C}=\bm{Q}_w\{\bm{P}-\mathbb{D}(\bm{P})\}\bm{D}\bm{Q}_w$, $\widetilde{\bm{Z}}=\bm{Q}_w\bm{Z}$ and the fact $\bm{P}\widetilde{\bm{Z}}=\widetilde{\bm{Z}}$. Then by Assumption \ref{Ass6},
$$\begin{aligned}
    A_1&=\bm{\Pi}^\top\bm{Z}^\top\bm{Q}_w\{\bm{P}-\mathbb{D}(\bm{P})\}\bm{D}\bm{Q}_w\bm{Z}\bm{\Pi}\\
    &=\bm{\Pi}^\top\widetilde{\bm{Z}}^\top\bm{P}\bm{D}\widetilde{\bm{Z}}\bm{\Pi}-\bm{\Pi}^\top\widetilde{\bm{Z}}^\top\mathbb{D}(\bm{P})\bm{D}\widetilde{\bm{Z}}\bm{\Pi}\\
    &=\bm{\Pi}^\top\widetilde{\bm{Z}}^\top\{\bm{I}-\mathbb{D}(\bm{P})\}\bm{D}\widetilde{\bm{Z}}\bm{\Pi}\\
    &=\bm{\Pi}^\top\widetilde{\bm{Z}}^\top\widetilde{\bm{Z}}\bm{\Pi}= n\tau+o(n).
\end{aligned}$$

In addition, for the term $A_2$, by Assumption \ref{Ass3}, we have
$$\begin{aligned}
    \operatorname{E}(A_2^2)=\bm{\Pi}^\top\bm{Z}^\top\bm{C}^\top\bm{V}\bm{C}\bm{Z}\bm{\Pi}&\lesssim \widetilde{n}\,\bm{\Pi}^\top\widetilde{\bm{Z}}^\top\bm{D}\{\bm{P}-\mathbb{D}(\bm{P})\}\bm{Q}_w\{\bm{P}-\mathbb{D}(\bm{P})\}\bm{D}\widetilde{\bm{Z}}\bm{\Pi}\\
    &\lesssim\widetilde{n}\,\bm{\Pi}^\top\widetilde{\bm{Z}}^\top\bm{D}\{\bm{P}-\mathbb{D}(\bm{P})\}\{\bm{P}-\mathbb{D}(\bm{P})\}\bm{D}\widetilde{\bm{Z}}\bm{\Pi}.
\end{aligned}$$
Note that by Assumption \ref{Ass1}, we have
$$\begin{aligned}
    \big\|\bm{D}\{\bm{P}-\mathbb{D}(\bm{P})\}\{\bm{P}-\mathbb{D}(\bm{P})\}\bm{D}\big\|_2\leq\|\bm{D}\|_2^2\|\bm{P}-\mathbb{D}(\bm{P})\|_2^2\lesssim\|\bm{P}\|_2^2+\|\mathbb{D}(\bm{P})\|_2^2=O(1).
\end{aligned}$$
Then by Assumptions \ref{Ass2} and \ref{Ass6}, we can obtain that 
$$\begin{aligned}
    \operatorname{E}(A_2^2)\lesssim\bm{\Pi}^\top\widetilde{\bm{Z}}^\top\widetilde{\bm{Z}}\bm{\Pi}=O(n\cdot\widetilde{n})=o(n^2).
\end{aligned}$$
Therefore, we can conclude that $A_2=o_p(n)$.

Similarly, for the term $A_3$, by Assumptions \ref{Ass1}, \ref{Ass2}, \ref{Ass3} and \ref{Ass6}, we have
$$\begin{aligned}
    \operatorname{E}(A_3^2)=\bm{\Pi}^\top\bm{Z}^\top\bm{C}\bm{V}\bm{C}^\top\bm{Z}\bm{\Pi}&\lesssim\widetilde{n}\,\bm{\Pi}^\top\widetilde{\bm{Z}}^\top\{\bm{P}-\mathbb{D}(\bm{P})\}\bm{D}\bm{Q}_w\bm{D}\{\bm{P}-\mathbb{D}(\bm{P})\}\widetilde{\bm{Z}}\bm{\Pi}\\
    &\lesssim\widetilde{n}\,\bm{\Pi}^\top\widetilde{\bm{Z}}^\top\{\bm{P}-\mathbb{D}(\bm{P})\}\{\bm{P}-\mathbb{D}(\bm{P})\}\widetilde{\bm{Z}}\bm{\Pi}\\
    &\lesssim\widetilde{n}\,\bm{\Pi}^\top\widetilde{\bm{Z}}^\top\widetilde{\bm{Z}}\bm{\Pi}=O(\widetilde{n}n),
\end{aligned}$$
where the last inequality follows from Assumption \ref{Ass1},
$$\big\|\{\bm{P}-\mathbb{D}(\bm{P})\}\{\bm{P}-\mathbb{D}(\bm{P})\}\big\|_2\lesssim\|\bm{P}\|_2^2+\|\mathbb{D}(\bm{P})\|_2^2=O(1).$$
Therefore, we can conclude that $A_3=O_p(\sqrt{\widetilde{n}n})=o_p(n)$.

For the term $A_4$, define $\bm{P}_w=\bm{W}(\bm{W}^\top\bm{W})^{-1}\bm{W}^\top$. Note that
$$\begin{aligned}
    A_4=&\bm{v}^\top(\bm{I}-\bm{P}_w)\{\bm{P}-\mathbb{D}(\bm{P})\}\bm{D}(\bm{I}-\bm{P}_w)\bm{v}\\
    =&\underbrace{\bm{v}^\top\{\bm{P}-\mathbb{D}(\bm{P})\}\bm{D}\bm{v}}_{A_{41}}-\underbrace{\bm{v}^\top\bm{P}_w\{\bm{P}-\mathbb{D}(\bm{P})\}\bm{D}\bm{v}}_{A_{42}}-\underbrace{\bm{v}^\top\{\bm{P}-\mathbb{D}(\bm{P})\}\bm{D}\bm{P}_w\bm{v}}_{A_{43}}+\underbrace{\bm{v}^\top\bm{P}_w\{\bm{P}-\mathbb{D}(\bm{P})\}\bm{D}\bm{P}_w\bm{v}}_{A_{44}}.
\end{aligned}$$
For the first part $A_{41}$, by Assumptions \ref{Ass1} and \ref{Ass3}, we have
$$\begin{aligned}
    \operatorname{E}(A_{41}^2)&=\operatorname{E}\Big\{\sum_{g=1}^G\sum_{h\neq g}^G\bm{v}_{[g]}^\top\bm{P}_{[g,h]}\bm{D}_{[h,h]}\bm{v}_{[h]}\Big\}^2\\
    &\lesssim\operatorname{E}\Big\{\sum_{g=1}^G\sum_{h< g}^G\bm{v}_{[g]}^\top\bm{P}_{[g,h]}\bm{D}_{[h,h]}\bm{v}_{[h]}\Big\}^2+\operatorname{E}\Big\{\sum_{g=1}^G\sum_{h> g}^G\bm{v}_{[g]}^\top\bm{P}_{[g,h]}\bm{D}_{[h,h]}\bm{v}_{[h]}\Big\}^2\\
    &=\sum_{g=1}^G\sum_{h\neq g}^G\operatorname{tr}(\bm{P}_{[g,h]}\bm{D}_{[h,h]}\bm{V}_h\bm{D}_{[h,h]}\bm{P}_{[h,g]}\bm{V}_g)\\
    &\lesssim \widetilde{n}^2 \sum_{g=1}^G\sum_{h=1}^G\operatorname{tr}(\bm{P}_{[g,h]}\bm{P}_{[h,g]})=\widetilde{n}^2 \sum_{g=1}^G\operatorname{tr}(\bm{P}_{[g,g]})=\widetilde{n}^2 \operatorname{tr}(\bm{P})=\widetilde{n}^2k.
\end{aligned}$$
Recall that $k<n$, then by Markov's inequality, we have $A_{41}=O_p(\widetilde{n}\sqrt{k})$.\\
For the second part $A_{42}$, note that $\bm{P}_w\bm{P}=0$, then by Cauchy's inequality, we have
$$\begin{aligned}
    \operatorname{E}(|A_{42}|)=\operatorname{E}(|\bm{v}^\top\bm{P}_{w}\mathbb{D}(\bm{P})\bm{D}\bm{v}|)\leq\sqrt{\operatorname{E}(\bm{v}^\top\bm{P}_{w}\bm{v})}\cdot\sqrt{\operatorname{E}\{\bm{v}^\top\bm{D}\mathbb{D}(\bm{P})\bm{P}_{w}\mathbb{D}(\bm{P})\bm{D}\bm{v}\}}.
\end{aligned}$$
By Assumptions \ref{Ass1} and \ref{Ass3}, we have
\begin{equation}\label{eq:A.1}
    \begin{aligned}
    &\operatorname{E}(\bm{v}^\top\bm{P}_{w}\bm{v})=\operatorname{tr}(\bm{P}_{w}\bm{V})\lesssim\widetilde{n}\operatorname{tr}(\bm{P}_{w})\lesssim\widetilde{n}w.\\
    &\operatorname{E}\{\bm{v}^\top\bm{D}\mathbb{D}(\bm{P})\bm{P}_{w}\mathbb{D}(\bm{P})\bm{D}\bm{v}\}=\operatorname{tr}\{\bm{P}_{w}\mathbb{D}(\bm{P})\bm{D}\bm{V}\bm{D}\mathbb{D}(\bm{P})\}\lesssim\widetilde{n}\operatorname{tr}(\bm{P}_{w})\lesssim\widetilde{n}w.
\end{aligned}
\end{equation}
Then we have $\operatorname{E}(|A_{42}|)=O(\widetilde{n}w)$.  Then by Markov's inequality, we can conclude that $A_{42}=O_p(\widetilde{n}w)$.\\
For the third part $A_{43}$, by Cauchy's inequality, we have
$$\begin{aligned}
    \operatorname{E}(|A_{43}|)\leq\sqrt{\operatorname{E}[\bm{v}^\top\{\bm{P}-\mathbb{D}(\bm{P})\}\bm{D}\bm{P}_w\bm{D}\{\bm{P}-\mathbb{D}(\bm{P})\}\bm{v}]}\cdot\sqrt{\operatorname{E}(\bm{v}^\top\bm{P}_w\bm{v})}.
\end{aligned}$$
By Assumptions \ref{Ass1} and \ref{Ass3}, we have
$$\begin{aligned}
    \operatorname{E}\!\big[\bm{v}^\top\{\bm{P}-\mathbb{D}(\bm{P})\}\bm{D}\bm{P}_w\bm{D}\{\bm{P}-\mathbb{D}(\bm{P})\}\bm{v}\big]&=\operatorname{tr}\!\big[\{\bm{P}-\mathbb{D}(\bm{P})\}\bm{D}\bm{P}_w\bm{D}\{\bm{P}-\mathbb{D}(\bm{P})\}\bm{V}\big]\\
    &\lesssim\widetilde{n}\operatorname{tr}\!\big[\{\bm{P}-\mathbb{D}(\bm{P})\}\bm{D}\bm{P}_w\bm{D}\{\bm{P}-\mathbb{D}(\bm{P})\}\big]\\
    &\lesssim\widetilde{n}\operatorname{tr}(\bm{P}_w)\big\|\bm{P}-\mathbb{D}(\bm{P})\big\|_2^2\|\bm{D}\|_2^2\\
    &\lesssim \widetilde{n}\operatorname{tr}(\bm{P}_w)=\widetilde{n}w.
\end{aligned}$$
By Equation \eqref{eq:A.1}, we have $\operatorname{E}(|A_{43}|)=O(\widetilde{n}w)$. Then by Markov's inequality, we have $A_{43}=O_p(\widetilde{n}w)$.\\
For the fourth part $A_{44}$, by Cauchy's inequality, we have
$$\operatorname{E}(|A_{44}|)=\operatorname{E}\{|\bm{v}^\top\bm{P}_w\mathbb{D}(\bm{P})\bm{D}\bm{P}_w\bm{v}|\}\leq\sqrt{\operatorname{E}(\bm{v}^\top\bm{P}_w\bm{v})}\cdot\sqrt{\operatorname{E}\{\bm{v}^\top\bm{P}_w\bm{D}\mathbb{D}(\bm{P})\mathbb{D}(\bm{P})\bm{D}\bm{P}_w\bm{v}\}}.$$
By Assumptions \ref{Ass1} and \ref{Ass3}, we have
$$\begin{aligned}
    \operatorname{E}\{\bm{v}^\top\bm{P}_w\bm{D}\mathbb{D}(\bm{P})\mathbb{D}(\bm{P})\bm{D}\bm{P}_w\bm{v}\}&=\operatorname{tr}\{\bm{P}_w\bm{D}\mathbb{D}(\bm{P})\mathbb{D}(\bm{P})\bm{D}\bm{P}_w\bm{V}\}\\
    &\lesssim\widetilde{n}\operatorname{tr}\{\bm{P}_w\bm{D}\mathbb{D}(\bm{P})\mathbb{D}(\bm{P})\bm{D}\bm{P}_w\}\\
    &\lesssim\widetilde{n}\operatorname{tr}(\bm{P}_w)=\widetilde{n}w.
\end{aligned}$$
Combined with Equation \eqref{eq:A.1}, we have $\operatorname{E}(|A_{44}|)=O(\widetilde{n}w)$. By Markov's inequality, we have $A_{44}=O_p(\widetilde{n}w)$. Then by Assumption \ref{Ass2} and the condition \(n_{\max}w=o(\sqrt n)\), we have
$$A_4=O_p(\widetilde{n}w+\widetilde{n}\sqrt{k})=o_p(n).$$
Furthermore, we can obtain that $\bm{x}^\top\bm{C}\bm{x}=\Gamma_n\{1+o_p(1)\}=n\tau+o_p(n)$.

Next, we consider the term $\bm{x}^\top\bm{C}\bm{u}$. Note that
$\bm{x}^\top\bm{C}\bm{u}=\bm{\Pi}^\top\bm{Z}^\top\bm{C}\bm{u}+\bm{v}^\top\bm{C}\bm{u}.$
Similar to the proof of $A_3=O_p(\sqrt{\widetilde{n}n})$ and $A_4=O_p(\widetilde{n}w+\widetilde{n}\sqrt{k})$, we have $\bm{\Pi}^\top\bm{Z}^\top\bm{C}\bm{u}=O_p(\sqrt{\widetilde{n}n})$, $\bm{v}^\top\bm{C}\bm{u}=O_p(\widetilde{n}w+\widetilde{n}\sqrt{k})$. 
Therefore, combined with $w^2\widetilde{n}^2=o(n)$, we have $\bm{x}^\top\bm{C}\bm{u}=O_p(\widetilde{n}\sqrt{n})$. Then we can conclude that
$$\begin{aligned}
    \widehat{\beta}^{\mathrm{CJIVE}}-\beta=\frac{\bm{x}^\top\bm{C}\bm{u}}{\bm{x}^\top\bm{C}\bm{x}}=\frac{O_p(\widetilde{n}\sqrt{n})}{n\tau+o_p(n)}=O_p(\widetilde{n}n^{-1/2}),
\end{aligned}$$
which completes the proof.
\end{proof}

\begin{Lemma}\label{lemma1}
    Let $\bm L$ denote the strictly lower block-triangular part of $\bm C$, with $\bm{L}_{[g,h]}=\bm{C}_{[g,h]}\bm{1}\{g>h\}$. Then there exists a positive constant $C$, such that
$$\|\bm{L}^\top\bm{L}\|_F\leq C\sqrt{\operatorname{tr}(\bm{C}\bm{C}^\top\bm{C}\bm{C}^\top)}.$$
\end{Lemma}
\begin{proof}
For a matrix $\bm{A}$, let $\sigma_i(\bm{A})$ denote the $i$-th singular value of $\bm{A}$. Then we can obtain that
\[
\|\bm{A}^\top\bm{A}\|_F^2
=
\sum_i \sigma_i^4(\bm{A})
=
\|\bm{A}\|_{S_4}^4.
\]
Therefore, we have $\|\bm{A}^\top\bm{A}\|_F=\|\bm{A}\|_{S_4}^2.$

Next, consider the blockwise lower-triangular truncation operator
$\mathscr{L}$ defined by
\[
\mathscr{L}(\bm{A})_{[g,h]}
=
\bm{A}_{[g,h]}\bm{1}\{g>h\}.
\]
Clearly, $\bm{L}=\mathscr{L}(\bm{C})$. Equivalently,
$\mathscr{L}$ is the Schur multiplier associated with the $0$--$1$
mask whose $(g,h)$-th block is $\bm{1}\{g>h\}
\bm{1}_{n_g}\bm{1}_{n_h}^\top.$
The corresponding mask satisfies property $(\beta)$ of
\cite{DoustGillespie2005}. Therefore, Corollary~3.9 of
\cite{DoustGillespie2005} implies that the lower-triangular truncation
operator is uniformly bounded on $S_4$. In particular, there exists
a constant $K_4<\infty$, such that
\[
\|\bm{L}\|_{S_4}
=
\|\mathscr{L}(\bm{C})\|_{S_4}
\leq
K_4\|\bm{C}\|_{S_4}.
\]
Then we have
$$\begin{aligned}
    \|\bm{L}^\top\bm{L}\|_F=\|\bm{L}\|_{S_4}^2\leq K_4^2\|\bm{C}\|_{S_4}^2=K_4^2\sqrt{\operatorname{tr}(\bm{C}\bm{C}^\top\bm{C}\bm{C}^\top)}.
\end{aligned}$$
Then the result follows by taking $C=K_4^2$.
\end{proof}
\begin{Lemma}\label{lemma2}
    Under Assumptions \ref{Ass1}--\ref{Ass6}, if $\widetilde{n}^2w^2/n\to 0$, then as $G\to\infty$, we have
    $$\frac{\Sigma_n^\circ}{\Sigma_n}\to 1.$$
\end{Lemma}
\begin{proof}
    By Cauchy's inequality, we have
$$\begin{aligned}
    |\Sigma_n^\circ-\Sigma_n|&=\Big|\!\operatorname{Var}\!\big(\bm{x}^\top\bm{C}\bm{u}\big)-\operatorname{Var}\!\big[\bm{x}^\top\{\bm{C}-\mathbb{D}(\bm{C})\}\bm{u}\big]\Big|\\
    &\leq\sqrt{\operatorname{Var}\!\big\{\bm{x}^\top\mathbb{D}(\bm{C})\bm{u}\big\}}\cdot\sqrt{\operatorname{Var}\!\big\{2\bm{x}^\top\bm{C}\bm{u}-\bm{x}^\top\mathbb{D}(\bm{C})\bm{u}\big\}}\\
    &\lesssim\sqrt{\operatorname{Var}\!\big\{\bm{x}^\top\mathbb{D}(\bm{C})\bm{u}\big\}}\cdot\Big[\sqrt{\operatorname{Var}\!\big(\bm{x}^\top\bm{C}\bm{u}\big)}+\sqrt{\operatorname{Var}\!\big\{\bm{x}^\top\mathbb{D}(\bm{C})\bm{u}\big\}}\Big].
\end{aligned}$$
Then it suffices to prove that $\operatorname{Var}\!\big\{\bm{x}^\top\mathbb{D}(\bm{C})\bm{u}\big\}/\Sigma_n\to 0$.
Note that
$$\begin{aligned}
    \bm{x}^\top\mathbb{D}(\bm{C})\bm{u}&=\bm{\Pi}^\top\bm{Z}^\top\mathbb{D}(\bm{C})\bm{u}+\bm{\delta}^\top\bm{W}^\top\mathbb{D}(\bm{C})\bm{u}+\bm{v}^\top\mathbb{D}(\bm{C})\bm{u}\\
    &=\underbrace{\sum_{g=1}^G\bm{\Pi}^\top\bm{Z}_{[g]}^\top\bm{C}_{[g,g]}\bm{u}_{[g]}}_{D_1}+\underbrace{\sum_{g=1}^G\bm{\delta}^\top\bm{W}_{[g]}^\top\bm{C}_{[g,g]}\bm{u}_{[g]}}_{D_2}+\underbrace{\sum_{g=1}^G\bm{v}_{[g]}^\top\bm{C}_{[g,g]}\bm{u}_{[g]}}_{D_3}.
\end{aligned}$$
By Equation \eqref{eq:A.6}, it suffices to prove $\operatorname{E}(D_1^2)=o(n)$, $\operatorname{E}(D_2^2)=o(n)$, $\operatorname{E}[\{D_3-\operatorname{E}(D_3)\}^2]=o(n)$.

By Assumptions \ref{Ass3}, \ref{Ass4} and Equation \eqref{eq:A.5}, we have
$$\begin{aligned}
    \operatorname{E}(D_1^2)&=\sum_{g=1}^G\bm{\Pi}^\top\bm{Z}_{[g]}^\top\bm{C}_{[g,g]}\bm{U}_g\bm{C}_{[g,g]}^\top\bm{Z}_{[g]}\bm{\Pi}\\
    &\lesssim\,\widetilde{n}\sum_{g=1}^G\bm{\Pi}^\top\bm{Z}_{[g]}^\top\bm{C}_{[g,g]}\bm{C}_{[g,g]}^\top\bm{Z}_{[g]}\bm{\Pi}\\
    &\leq\,\widetilde{n}\sum_{g=1}^G\|\bm{Z}_{[g]}\bm{\Pi}\|_2^2\|\bm{C}_{[g,g]}\|_F^2\\
    &\lesssim\,\widetilde{n}^2\|\mathbb{D}(\bm{C})\|_F^2=O(\widetilde{n}^2w)=o(n).
\end{aligned}$$
Similarly, we can prove that $\operatorname{E}(D_2^2)=o(n)$. In addition, by Assumptions \ref{Ass3}, \ref{Ass4} and Equation \eqref{eq:A.5}, 
$$\begin{aligned}
    \operatorname{E}[\{D_3-\operatorname{E}(D_3)\}^2]&\leq \sum_{g=1}^G\operatorname{E}\!\big\{(\bm{v}_{[g]}^\top\bm{C}_{[g,g]}\bm{u}_{[g]})^2\big\}\\
    &\leq \sum_{g=1}^G\operatorname{E}\!\big\{\|\bm{C}_{[g,g]}\|_F^2\|\bm{v}_{[g]}\|_2^2\|\bm{u}_{[g]}\|_2^2\big\}\\
    &\lesssim\,\widetilde{n}^2\|\mathbb{D}(\bm{C})\|_F^2=O(\widetilde{n}^2w)=o(n),
\end{aligned}$$
which completes the proof.
\end{proof}
\begin{Lemma}\label{lemma3}
    Denote $\ell_h=\operatorname{tr}\{(\bm{P}_w)_{[h,h]}\}$. Under Assumption \ref{Ass3}, we have 
    $$\operatorname{E}\|(\bm{P}_w\bm{u})_{[h]}\|_2^4\lesssim \widetilde{n}^2\ell_h^2,~~~~\operatorname{E}\|(\bm{P}_w\bm{v})_{[h]}\|_2^4\lesssim \widetilde{n}^2\ell_h^2.$$
\end{Lemma}
\begin{proof}
    By Rosenthal's inequality and Assumption \ref{Ass3}, we have
    $$\begin{aligned}
    \operatorname{E}\|(\bm{P}_w\bm{u})_{[h]}\|_2^4&=\operatorname{E}\Big\|\sum_{g=1}^G(\bm{P}_w)_{[h,g]}\bm{u}_{[g]}\Big\|_2^4\\
    &\lesssim\Big\{\sum_{g=1}^G\operatorname{E}\|(\bm{P}_w)_{[h,g]}\bm{u}_{[g]}\|_2^2\Big\}^2+\sum_{g=1}^G\operatorname{E}\|(\bm{P}_w)_{[h,g]}\bm{u}_{[g]}\|_2^4\\
    &\lesssim \Big\{\sum_{g=1}^G\|(\bm{P}_w)_{[h,g]}\|_F^2\|\bm{U}_g\|_2\Big\}^2+\sum_{g=1}^G\|(\bm{P}_w)_{[h,g]}\|_F^4\sum_{i,j\in[g]}\operatorname{E}(u_i^2u_j^2)\\
    &\lesssim \widetilde{n}^2\Big\{\sum_{g=1}^G\|(\bm{P}_w)_{[h,g]}\|_F^2\Big\}^2=\widetilde{n}^2\ell_h^2.
\end{aligned}$$
Similarly, we can prove that $\operatorname{E}\|(\bm{P}_w\bm{v})_{[h]}\|_2^4\lesssim \widetilde{n}^2\ell_h^2$.
\end{proof}
\end{document}